\documentclass[pdflatex,sn-mathphys-num]{sn-jnl}

\usepackage{graphicx}
\usepackage{amsmath,amssymb}
\usepackage{bm}
\usepackage{booktabs}
\usepackage{xspace}
\usepackage{xcolor}
\usepackage{textcomp}
\usepackage{tikz}
\def\shownotes{0}   	%
\usetikzlibrary{calc,decorations.pathreplacing,arrows.meta,positioning}
\newcommand{\Lins}{L_{\mathrm{ins}}}
\newcommand{\lpuc}{\ell_{\mathrm{puc}}}

\newcommand{\Lpath}{L_{\mathrm{path}}}

\newcommand{\Pzero}{P_{0}}

\newcommand{\Deltasens}{\Delta P_{\mathrm{sens}}}

\newcommand{\Ebnd}{E_{\mathrm{bnd}}}
\newcommand{\Eint}{E_{\mathrm{int}}}

\newcommand{\Kmax}{K_{\mathrm{max}}}

\newcommand{\havg}{\bar h}
\newcommand{\Tint}{T_{\mathrm{int}}}

\newcommand{\allreduce}{\textsc{AllReduce}\xspace}
\providecommand{\ie}{\emph{i.e.,} }
\providecommand{\eg}{\emph{e.g.,} }
\providecommand{\myparab}[1]{\noindent\textbf{#1}}
\ifnum\shownotes=1
\newcommand{\authnote}[2]{{ $\ll$\textsf{\footnotesize #1 notes: #2}$\gg$}}
\newcommand{\Anote}[1]{{\color{red}{\bf{\authnote{Arjun}{#1}}}}}
\newcommand{\Rnote}[1]{{\color{blue}{\bf{\authnote{Rachee}{#1}}}}}
\else
\newcommand{\authnote}[2]{\ignorespaces}
\newcommand{\Anote}[1]{\ignorespaces}
\newcommand{\Rnote}[1]{\ignorespaces}
\fi
\usepackage{etoolbox}
\makeatletter
\patchcmd{\@maketitle}{Corresponding author(s). E-mail(s):}{Corresponding authors:}{}{}
\renewcommand\email[1]{\global\advance\emailcnt by 1\relax
  \if@corauemail
    \ifx\corrauthemail\@empty\g@addto@macro\corrauthemail{\textcolor{blue}{#1}}%
    \else\g@addto@macro\corrauthemail{, \textcolor{blue}{#1}}\fi
  \else
    \ifx\authemail\@empty\g@addto@macro\authemail{\textcolor{blue}{#1}}%
    \else\g@addto@macro\authemail{, \textcolor{blue}{#1}}\fi
  \fi}
\makeatother

\begin{document}

\title[]{Computation-In-Transit with Programmable Integrated Photonics}
\author*[1]{\fnm{Arjun} \sur{Devraj}}\email{adevraj@cs.cornell.edu}
\author[2]{\fnm{Bill} \sur{Owens}}\email{owens@nysernet.org}
\author[3]{\fnm{Michal} \sur{Lipson}}\email{ml3745@columbia.edu}
\author*[1]{\fnm{Rachee} \sur{Singh}}\email{rachee@cs.cornell.edu}

\affil[1]{\orgname{Cornell University}, \orgaddress{\city{Ithaca}, \state{NY}, \country{USA}}}
\affil[2]{\orgname{NYSERNet}, \orgaddress{\city{Syracuse}, \state{NY}, \country{USA}}}
\affil[3]{\orgname{Columbia University}, \orgaddress{\city{New York}, \state{NY}, \country{USA}}}

 \abstract{
Computing systems implement communication and computation on separate hardware. As a result, computing on data in transit requires converting optical signals to electrical form and back. These conversions cost 20--30~pJ per bit at every network switch, far more than the arithmetic itself. Here, we show that a programmable silicon photonic mesh can perform arithmetic while routing light, at negligible additional electrical energy. We leverage the balanced Mach--Zehnder interferometer, which outputs the mean intensity of two incoherent inputs, to perform \emph{computation-in-transit}, averaging $N$ independent optical inputs in $\log_2 N$ stages. On a commercial photonic mesh, we demonstrate four-input averaging with no symbol errors. Applying computation-in-transit to gradient averaging during distributed training of a large language model shows that our fixed-point quantization achieves training loss within 0.65\% of a digital baseline. An analytical model quantifies the scaling limits of computation-in-transit. These results establish programmable photonics as a substrate for in-network computation.}


\maketitle
\section{Introduction}\label{sec:intro}
Modern distributed computing relies on the premise that computation and communication are distinct functions realized by distinct hardware. In compute hardware (\eg CPUs, GPUs), data is represented as register values that are manipulated by arithmetic logic units (ALUs). To transmit data from one compute element to another, data is first converted into a format suitable for communication using a serializer/deserializer (SerDes), which converts parallel electrical lanes into high-speed serial streams (${\sim}5$~pJ per bit today~\cite{park2023serdes}). Because links between racks in modern datacenters are primarily optical~\cite{cheng2018photonic, minkenberg2021copkgd}, these streams must then be modulated onto optical carriers for transmission. At the receiver, the reverse process converts the optical signal back to the electrical domain, deserializes it, and delivers it to the next compute element~\cite{miller2017attojoule}. In large-scale datacenters, these optical--electrical conversions are not limited to the source and destination alone. Network switches encountered on the path between compute elements in datacenters also convert and retransmit signals. In fact, an electrical packet switch spends 20--30~pJ per bit to receive, switch, and resend its data~\cite{cheng2018photonic}, so the energy cost of domain conversions accumulates hop by hop.

\begin{figure}[h]
\centering
\begin{tikzpicture}[
    x=1cm, y=1cm,
    font=\fontsize{7}{8}\selectfont,
    cell/.style={minimum height=0.36cm, minimum width=0.5cm, inner sep=0pt, outer sep=0pt,
                text height=1.5ex, text depth=0.3ex, anchor=west},
    conv/.style={cell, fill=red!60!black!30},
    elec/.style={cell, fill=black!18},
    opt/.style={cell, fill=teal!70!black!40},
    fwd/.style={conv, minimum width=0.365cm, font=\fontsize{5}{6}\selectfont},
    row/.style={anchor=east, inner sep=0pt, align=right},
    hdr/.style={anchor=base, inner sep=0pt},
    panel/.style={anchor=base west, inner sep=0pt, font=\fontsize{7}{8}\selectfont\bfseries},
    rule/.style={draw=black!75, line width=0.4pt},
    box/.style={draw=black!75, line width=0.5pt, inner sep=2.5pt},
]

\def\ya{0} \def\yb{-0.45} \def\yc{-0.9} \def\yd{-1.35} \def\yi{-1.95}

\node[panel] at (0, 0.4) {(a)};
\node[box] (ic) at (1.0, -0.975) {Interconnect};
\foreach \k/\x/\y in {1/0.42/0, 2/1.58/0, 3/0.42/-1.95, 4/1.58/-1.95} {
    \node[box] (g\k) at (\x, \y) {GPU\k};
    \draw[rule] (g\k) -- (ic);
}

\begin{scope}[shift={(3.8,0)}]
    \node[panel] at (-1.0, 0.4) {(b)};
    \foreach \k/\y in {1/\ya, 2/\yb, 3/\yc, 4/\yd} {
        \node[row] at (-0.12, \y) {GPU\k};
    }
    \node[row] at (-0.12, \yi) {Inter-\\connect};

    \foreach \x/\lbl in {0/Round 1, 1.68/Round 2, 3.8/Round $2(N{-}1)$} {
        \node[hdr] at ({\x+0.79}, 0.4) {\lbl};
        \foreach \y in {\ya, \yb, \yc, \yd} {
            \node[conv] at (\x, \y) {Tx};
            \node[conv] at ({\x+0.54}, \y) {Rx};
            \node[elec] at ({\x+1.08}, \y) {C};
        }
        \foreach \k in {1,...,4} {
            \node[fwd] at ({\x+0.405*(\k-1)}, \yi) {F\k};
        }
    }
    \node at (3.53, -0.675) {$\cdots$};
    \draw[rule, -{Stealth[length=3pt]}] (0, -2.3) -- (5.45, -2.3);
    \node[anchor=north east, inner sep=2pt] at (5.45, -2.3) {time};
\end{scope}

\begin{scope}[shift={(10.95,0)}]
    \node[panel] at (-1.0, 0.4) {(c)};
    \foreach \k/\y in {1/\ya, 2/\yb, 3/\yc, 4/\yd} {
        \node[row] at (-0.12, \y) {GPU\k};
    }
    \node[row] at (-0.12, \yi) {Inter-\\connect};

    \node[hdr] at (0.79, 0.4) {One shot};
    \foreach \y in {\ya, \yb, \yc, \yd} {
        \node[conv] at (0, \y) {Tx};
        \node[conv] at (1.08, \y) {Rx};
    }
    \node[opt] at (0.54, \yi) {Avg};
    \draw[rule, -{Stealth[length=3pt]}] (0, -2.3) -- (1.62, -2.3);
    \node[anchor=north east, inner sep=2pt] at (1.62, -2.3) {time};
\end{scope}

\begin{scope}[shift={(1.6,-3.1)}]
    \foreach \x/\sty/\lbl in {0/conv/{O/E conversion}, 2.8/elec/{electrical computation}, 6.4/opt/{optical computation}} {
        \node[\sty, minimum width=0.36cm] at (\x, 0) {};
        \node[anchor=west, inner sep=0pt] at ({\x+0.46}, 0) {\lbl};
    }
\end{scope}

\end{tikzpicture}
\caption{\textbf{Domain conversions dominate the cost of distributed \allreduce.}
\textbf{a}, Four GPUs exchange data through a shared interconnect.
\textbf{b}, State-of-the-art \allreduce{} implementations run a
multi-round protocol. In each round, every GPU transmits a chunk of data (Tx)
with an electrical-to-optical (E--O) conversion, receives another chunk (Rx) with an
optical-to-electrical (O--E) conversion, and adds the received chunk to its local buffer
in a compute step (C). The interconnect routes one message per sending
GPU per round (F1--F4), and each routing event incurs a full
O--E--O conversion. The pattern repeats $2(N{-}1)$ times for $N$
GPUs. \textbf{c}, Computation-in-transit achieves the same \allreduce{}
on a programmable silicon photonic interconnect. Each GPU performs one Tx and one Rx
for the entire collective, and the interconnect routes and averages the
signals while they remain in the optical domain. Only the endpoint
conversions remain, as these are unavoidable.}
\label{fig:allreduce-overview}
\end{figure}
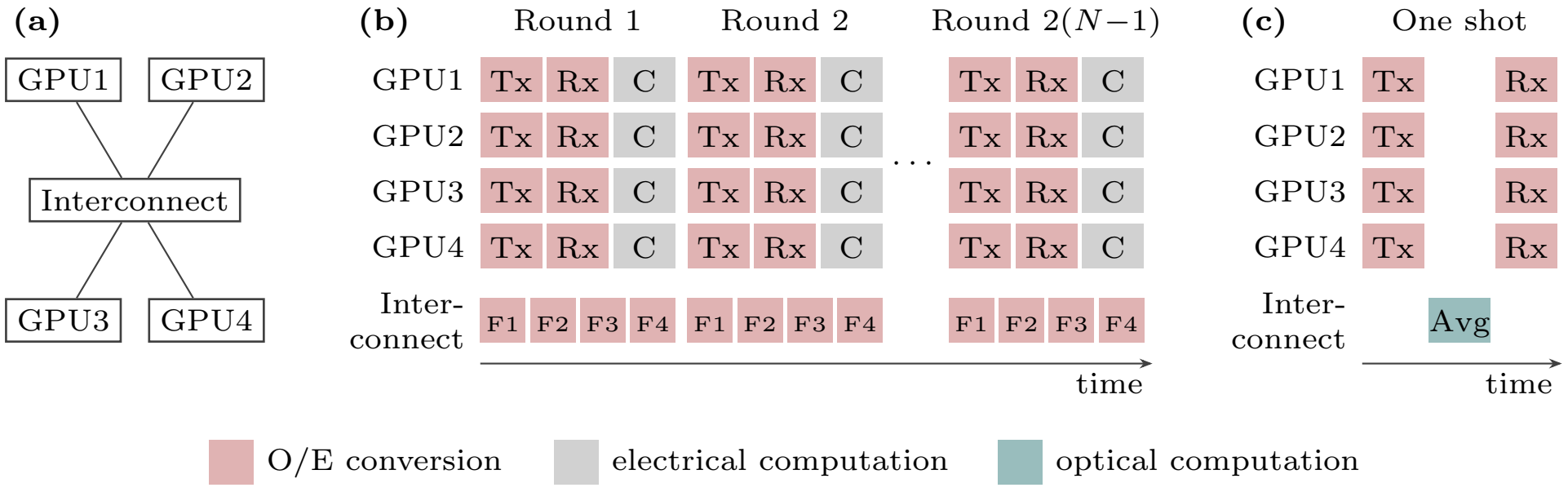

Domain conversions are particularly costly for collective communication, \ie group operations that transport and combine data across many compute endpoints. Collectives are the dominant communication operations in distributed machine learning (ML) and scientific computing, where many parallel processes across different machines must frequently communicate intermediate results. A collective proceeds in discrete, sequential \emph{rounds}. In each round, data is sent over the interconnect between compute elements, converted and deserialized into the electrical domain, processed electronically, and then re-serialized and launched back onto the optical medium to transmit data for the next round. Therefore, the cost of a collective includes not only communication latency, but also the cost of crossing between the communication and compute domains several times in each round of the collective. For example, the \allreduce collective computes the global average of a distributed data buffer and returns it to all participants. Each \allreduce operation requires interleaving multiple rounds of communication with local computation, so each round incurs domain conversion overheads (Fig.~\ref{fig:allreduce-overview}b).

Electrical in-network computation~\cite{graham2016sharpin} addresses a part of this inefficiency by embedding ALUs in electrical network switches, thereby reducing the number of communication rounds at the cost of additional switch resources. However, the underlying domain-conversion overheads remain due to the strict separation of compute and communication hardware. Computation is still performed only after optical signals have been converted back into the electrical domain, and this cost only increases with each electrical switch along the network path.

\begin{figure}[h!]
  \centering
  \includegraphics[width=0.99\textwidth]{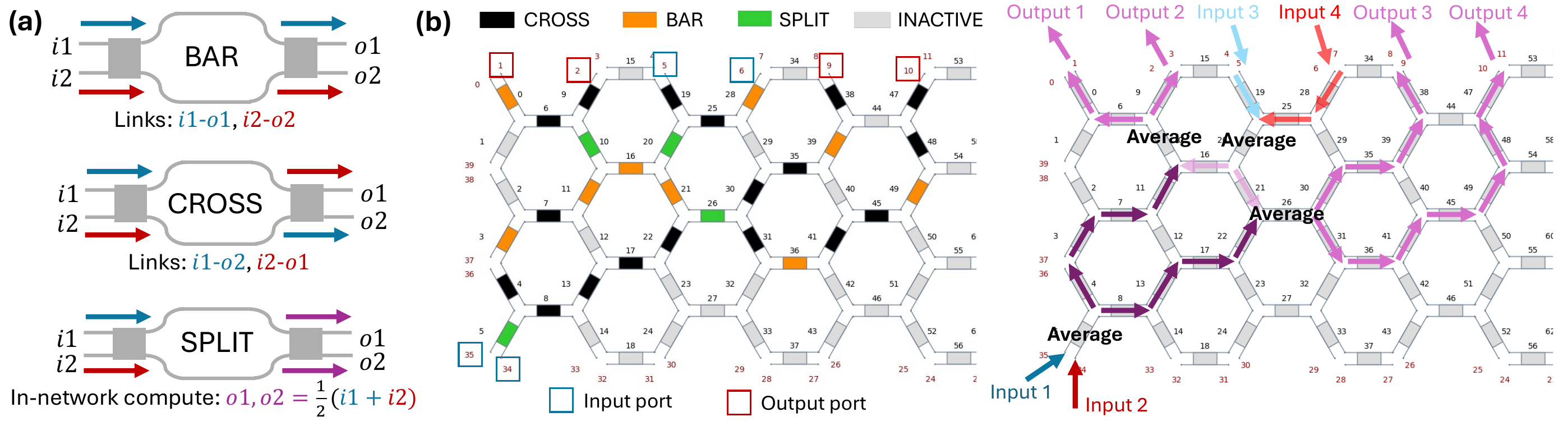}
  \caption{\textbf{Programmable unit cells both route and average optical signals.} \textbf{a}, The three programmable states of a PUC (Mach--Zehnder interferometer). BAR ($\phi=\pi$) and CROSS ($\phi=0$) route each input to a single output, whereas SPLIT ($\phi=\pi/2$) emits the mean intensity of the two inputs on both output ports. \textbf{b}, Hexagonal MZI mesh programmed for simultaneous routing and four-input averaging. Each of the four inputs enters at a port along the perimeter and is routed to and passes through two SPLIT PUCs. All four output ports therefore emit the global average, and the signals remain entirely in the optical domain throughout.}
  \vspace{-1.5em}
\label{fig:mesh}
\end{figure}

In this work, we address these domain-conversion inefficiencies with a paradigm we call \emph{computation-in-transit}, in which the interconnect not only transports data between endpoints, but also executes specific computational operations as data propagates. We instantiate computation-in-transit for  \allreduce, the most widely used collective communication primitive in distributed ML. \allreduce requires every participant to both contribute to and receive the global element-wise average, \ie reduction, of a shared data buffer. In our scheme, the interconnect between compute elements (Fig.~\ref{fig:allreduce-overview}a) performs the reduction \emph{during} transmission such that each endpoint sends its local buffer exactly once, and the globally averaged result arrives at every receiver, without intermediate domain crossings, multi-round computation, or additional switch hardware dedicated to computation (Fig.~\ref{fig:allreduce-overview}c).

Programmable integrated photonic (PIP) meshes are a natural hardware substrate for realizing computation-in-transit since they combine the physical ingredients of an interconnect and a processor within the same optical medium. As interconnects, they provide reconfigurable, low-energy switching fabrics to route optical signals without repeated electrical conversion~\cite{perez2024general, perez2024scalin, pipswitch}. As photonic processors, they can implement linear operations, such as matrix multiplication~\cite{wright2021deep, shen2017deep, tait2017parallel} and convolution~\cite{feldmann2021parallel}. However, these two capabilities have been pursued in isolation. Existing PIP systems are programmed either to transport signals or to process them, preserving the conventional hardware boundary between computation and communication.

Computation-in-transit uses a simple physical property of the Mach--Zehnder interferometer (MZI), the unit cell from which such meshes are constructed~\cite{harris2018linear,bogaerts2020programmable}. When an MZI is operated in its balanced state and driven by incoherent optical inputs, the time-averaged power at each output equals the arithmetic mean of the two input powers. By recursively composing such balanced MZIs with conventional routing states across the mesh, computation-in-transit directly embeds \allreduce into the interconnect such that signals are routed, reduced, and replicated as they propagate through the PIP mesh. We show that this principle can be harnessed to realize one-shot analog \allreduce in a practical programmable photonic system (Fig.~\ref{fig:mesh}).

In computation-in-transit, $N$ compute endpoints encode data as optical intensities and inject them into the PIP mesh. After $\log_2{N}$ averaging stages within the mesh, each compute element obtains the global average. Since our scheme only uses incoherent optical intensity in computation, the endpoints can operate with independent lasers. This avoids the need for phase locking, making our approach compatible with realistic hardware platforms for distributed ML and scientific computing. We validate our method experimentally on PIP mesh hardware and show that computation-in-transit can accurately realize the \allreduce collective. We apply the resulting \allreduce characteristics to gradient aggregation for data-parallel training of a large language model (LLM) and show convergence close to digital baselines while reducing a multi-round, multi-domain \allreduce to a single pass entirely in the optical domain. Finally, we develop an analytical model of scaling computation-in-transit by quantifying the necessary mesh resources, optical loss, and receiver resolution. A preliminary version of the hardware demonstration appeared in a conference paper~\cite{devraj2026lightreduce}. This article extends that work with additional hardware experiments, a procedure for calibrating power levels across inputs, a quantification of energy consumption, and an analytical scaling model of computation-in-transit.

\section{Results}\label{sec:results}

The building block of a programmable integrated photonic (PIP) mesh is the programmable unit cell (PUC). A PUC is a Mach--Zehnder interferometer (MZI) consisting of two 50/50 directional couplers and an internal differential phase shift $\phi$ between its two arms~\cite{harris2018linear,bogaerts2020programmable}. Each PUC implements a $2{\times}2$ unitary transformation $U(\phi)$ on the input optical fields $[E_1,\,E_2]^T$, producing output intensities:

\begin{align}
I_1' &= s^2 |E_1|^2 + c^2 |E_2|^2 + 2sc\,\Re\{E_1 E_2^*\} \label{eq:I1}\\
I_2' &= c^2 |E_1|^2 + s^2 |E_2|^2 - 2sc\,\Re\{E_1 E_2^*\} \label{eq:I2}
\end{align}
where $s = \sin(\phi/2)$, $c = \cos(\phi/2)$. For signal routing in the mesh, the PUC is set to either $\phi=0$ (CROSS: input~1 routes to output~2) or $\phi=\pi$ (BAR: input~1 routes to output~1), as shown in Fig.~\ref{fig:mesh}a.

Our key insight is that when $\phi = \pi/2$ (Fig.~\ref{fig:mesh}a, SPLIT state), $s = c = 1/\sqrt{2}$, which uses the PUC as a balanced beam splitter. The third term ($\Re\{E_1E_2^*\}$) in Eqs.~\eqref{eq:I1}--\eqref{eq:I2} results from the interference between input fields $E_1$ and $E_2$. However, when the two inputs originate from independent laser sources---as is the case in datacenter environments where each compute endpoint (\eg GPU) uses its own transceiver---there is no stable phase relationship between $E_1$ and $E_2$. Over the detector integration time, $\mathbb{E}[\Re\{E_1 E_2^*\}] = 0$, so both outputs are simply the arithmetic mean of the input intensities~\cite{mandelwolf1965,forrester1955}:
\begin{equation}
I_1' = I_2' = \tfrac{1}{2}\bigl(|E_1|^2 + |E_2|^2\bigr)
\label{eq:averaging}
\end{equation}

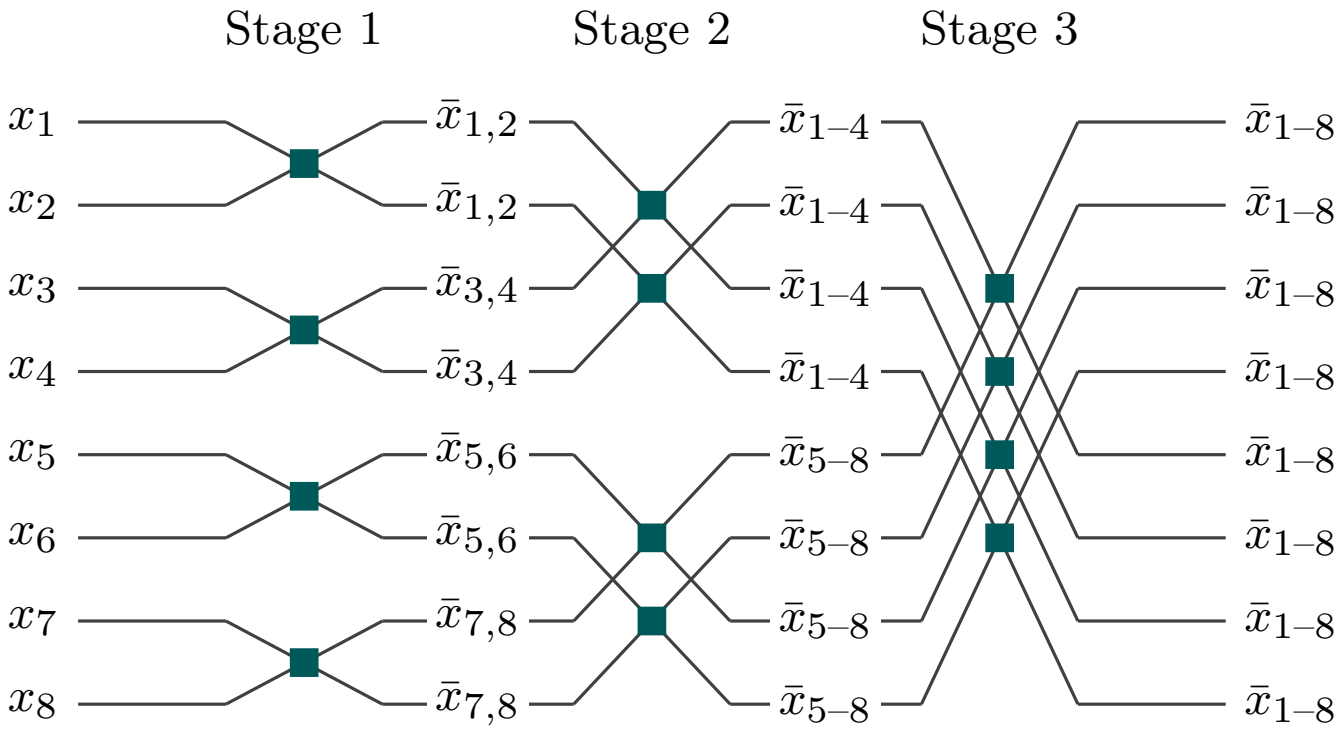
\begin{figure}[h!]
\centering
\begin{tikzpicture}[
    x=1.15cm, y=-0.55cm,
    wire/.style={draw=black!75, line width=0.6pt},
    split/.style={draw=teal!70!black, fill=teal!70!black, minimum size=5pt, inner sep=0pt},
    val/.style={font=\scriptsize, fill=white, inner sep=1.5pt},
]

\foreach \x/\lbl in {1.6/Stage 1, 3.6/Stage 2, 5.6/Stage 3} {
    \node[font=\small, anchor=south] at (\x, -0.6) {\lbl};
}

\foreach \i in {0,...,7} {
    \draw[wire] (0.3, \i) -- (1.15, \i);
    \draw[wire] (2.05, \i) -- (3.15, \i);
    \draw[wire] (4.05, \i) -- (5.15, \i);
    \draw[wire] (6.05, \i) -- (6.9, \i);
}

\foreach \xs/\pairs in {1.6/{0/1,2/3,4/5,6/7}, 3.6/{0/2,1/3,4/6,5/7}, 5.6/{0/4,1/5,2/6,3/7}} {
    \foreach \a/\b in \pairs {
        \draw[wire] ({\xs-0.45}, \a) -- ({\xs+0.45}, \b);
        \draw[wire] ({\xs-0.45}, \b) -- ({\xs+0.45}, \a);
        \node[split] at (\xs, {(\a+\b)/2}) {};
    }
}

\foreach \i in {0,...,7} {
    \pgfmathtruncatemacro{\k}{\i+1}
    \node[font=\scriptsize, anchor=east] at (0.3, \i) {$x_{\k}$};
    \node[font=\scriptsize, anchor=west] at (6.9, \i) {$\bar x_{1\text{--}8}$};
}

\foreach \i/\lbl in {0/{1,2}, 1/{1,2}, 2/{3,4}, 3/{3,4}, 4/{5,6}, 5/{5,6}, 6/{7,8}, 7/{7,8}} {
    \node[val] at (2.6, \i) {$\bar x_{\lbl}$};
}
\foreach \i/\lbl in {0/{1\text{--}4}, 1/{1\text{--}4}, 2/{1\text{--}4}, 3/{1\text{--}4}, 4/{5\text{--}8}, 5/{5\text{--}8}, 6/{5\text{--}8}, 7/{5\text{--}8}} {
    \node[val] at (4.6, \i) {$\bar x_{\lbl}$};
}

\end{tikzpicture}
\caption{\textbf{A butterfly of SPLIT operations averages $N$ inputs in $\log_2 N$ stages.} Butterfly averaging network for $N=8$ inputs ($m=\log_{2}N=3$ stages). Each filled square is a SPLIT PUC, which outputs the average of its two inputs on each port. Every stage requires $N/2=4$ SPLITs. After stage~$j$, $N/2^j$ distinct partial averages remain, each replicated $2^j$ times, so every output has the global mean after the final stage. Both routing and averaging are implemented by the same photonic mesh.}
\label{fig:butterfly}
\end{figure}

\myparab{Computation-in-transit for collective averaging.}
Unlike the current state of the art (Fig.~\ref{fig:allreduce-overview}b) that requires interleaving routing and computation over multiple steps, we leverage this passive photonic averaging to perform \allreduce in a single communication step. Our approach enables using the same physical substrate for both routing and computation, in contrast to electrical in-network computation, which requires special-purpose switch hardware to implement computation within the network. Our algorithm consists of a butterfly network of SPLIT operations that recursively averages pairs of signals until every output emits the global mean (Fig.~\ref{fig:butterfly}).

For $N=2^m$ inputs, stage $j$ pairs signals separated by stride $2^{j-1}$ and applies $N/2$ SPLIT PUCs in parallel. Each SPLIT generates the same partial average on both ports, doubling the number of signals that contain each input in each stage. Thus, after $m=\log_2 N$ stages, every output has the same global average. In total, the logical reduction requires $S(N)=\frac{N}{2}\log_2 N$ SPLIT operations. The same PUCs implement both routing (BAR/CROSS) and averaging (SPLIT), so the algorithm does not require a separate compute element beyond the interconnect itself. In fact, the very SPLIT PUCs used to average two inputs are also used to route their output signals to the next PUC in the interconnect. Fig.~\ref{fig:mesh}b shows how we embed the butterfly computation of Fig.~\ref{fig:butterfly} in a hexagonal photonic mesh.

Our scheme ensures that the output of every SPLIT operation (\ie partial average in the butterfly network shown in Fig.~\ref{fig:butterfly}) is immediately consumed as input to the next stage. This ensures that the total optical power is preserved (aside from the inherent optical loss along the path).

\myparab{Power consumption of computation-in-transit.}
The averaging of incoherent inputs occurs \emph{while} signals are being routed through the mesh. Each MZI state is set by a thermo-optic heater that applies a differential phase $\phi$ between its arms. A typical silicon-on-insulator heater consumes several mW for a full $\pi$ shift~\cite{harris2014efficient, bogaerts2020programmable}. In an ideal MZI, BAR ($\phi = \pi$) dissipates $P_\pi$, SPLIT ($\phi = \pi/2$) dissipates ${\sim}P_\pi/2$, and CROSS ($\phi = 0$) dissipates zero. In practice, however, each PUC requires a bias to compensate for fabrication offsets~\cite{lu2017performance,bogaerts2020programmable}. Nonetheless, the marginal power cost of computation compared to pure routing is effectively zero because the power required for a SPLIT PUC is in between that of the BAR and CROSS states, which are used for routing. We confirm this experimentally on a commercial PIP mesh, the iPronics SmartLight Processor~\cite{perez2024general}, which lays out PUCs in a hexagonal mesh (Fig.~\ref{fig:mesh}b). We compare the total heater power of the four-input averaging circuit (Fig.~\ref{fig:mesh}b) to a similar circuit used for routing, by setting the four SPLIT PUCs to BAR or CROSS states instead. The hardware estimates confirm that the total heater power for computation-in-transit falls between the two routing circuits (Table~\ref{tab:heater}).

\begin{table}[t]
\caption{Heater power (mW) of the four-input averaging circuit on the SmartLight processor and of the same 33 PUCs but solely used for routing, \ie with the four SPLIT PUCs set to BAR or CROSS. Power is calculated using the heater drive currents measured on our device and the datasheet's $P_\pi = 1.34$~mW.}\label{tab:heater}
\centering
\begin{tabular}{l c c c}
\toprule
\textbf{Configuration} & \textbf{Total} & \textbf{Per PUC, mean (range)} & \textbf{$\Delta$} \\
\midrule
Routing (SPLIT $\to$ BAR)   & 39.97 & 1.21 (0.20--2.68) & $-1.34$ \\
Averaging                    & 41.31 & 1.25 (0.23--2.68) & --- \\
Routing (SPLIT $\to$ CROSS) & 42.65 & 1.29 (0.23--2.68) & $+1.34$ \\
\botrule
\end{tabular}
\end{table}

\begin{figure*}[t]
\centering
\def\pnl#1#2#3{\sbox1{\includegraphics[width=#2]{#3}}\raisebox{-\ht1}{\usebox1\llap{\makebox[\wd1][l]{\raisebox{\ht1}{\fontfamily{phv}\fontsize{10}{12}\selectfont #1}}}}}%
\sbox0{\includegraphics[width=0.627\textwidth]{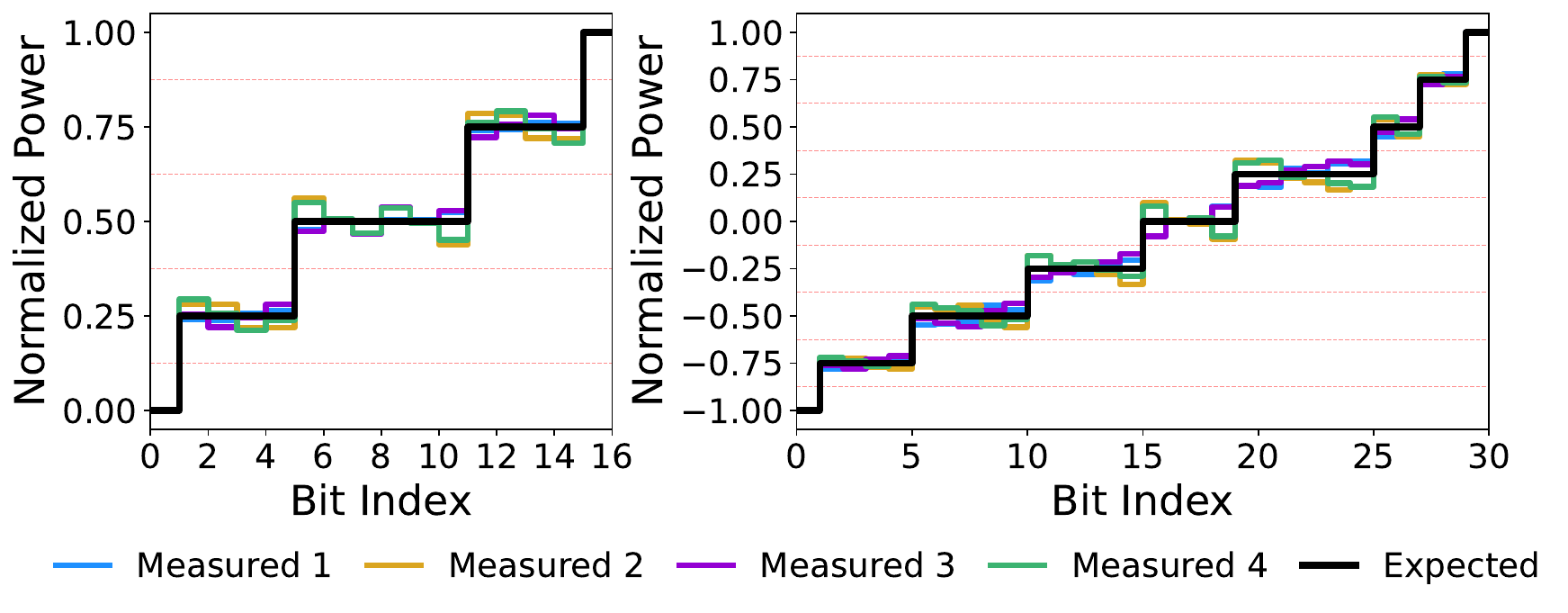}}%
\pnl{a}{0.327\textwidth}{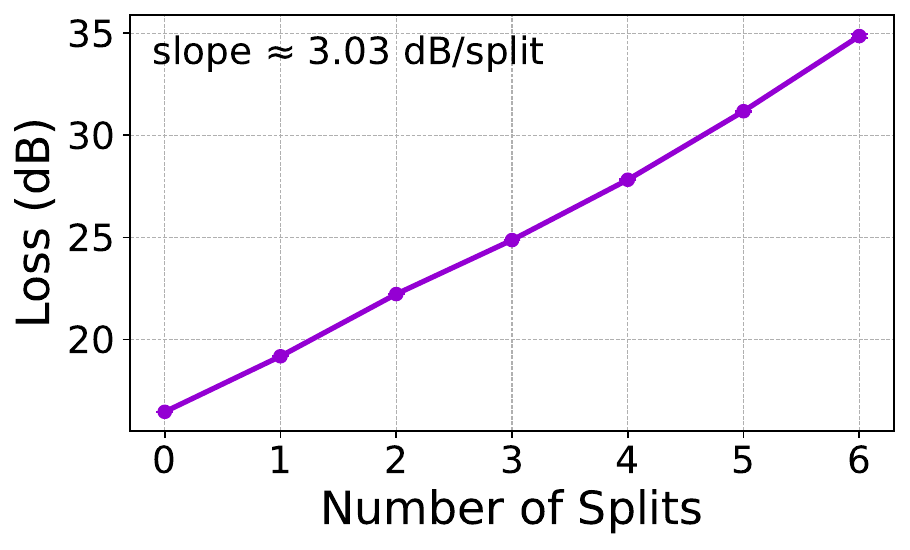}\hfill
\raisebox{-\ht0}{\usebox0\llap{\makebox[\wd0][l]{\raisebox{\ht0}{\fontfamily{phv}\fontsize{10}{12}\selectfont b\hspace{\dimexpr0.400\wd0-0.5em\relax}c}}}}\\[12pt]
\pnl{d}{0.325\textwidth}{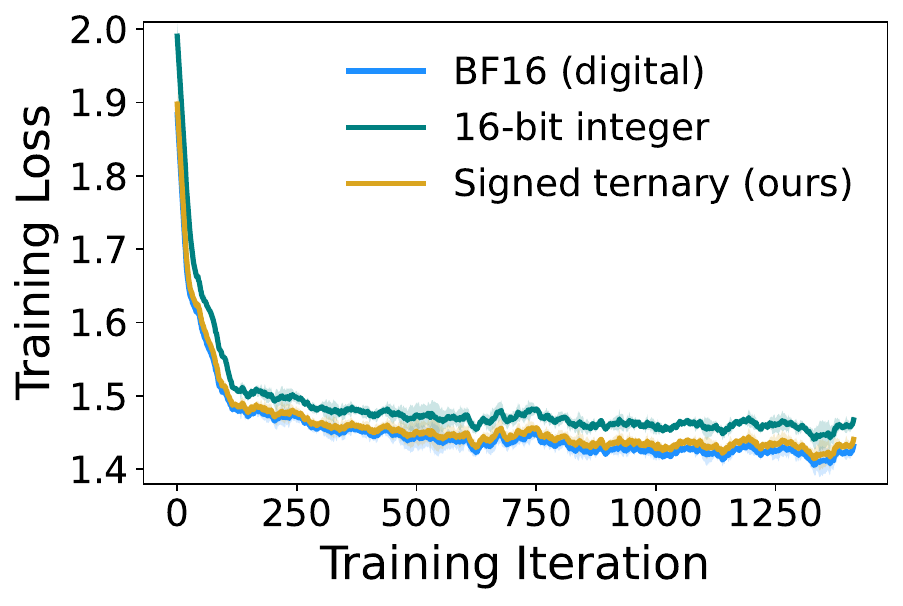}\hfill
\pnl{e}{0.325\textwidth}{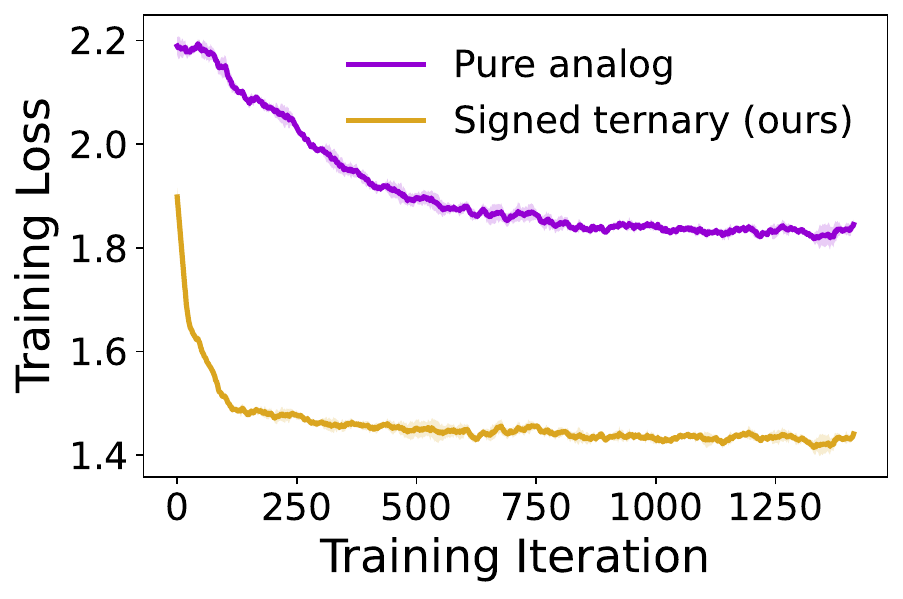}\hfill
\pnl{f}{0.320\textwidth}{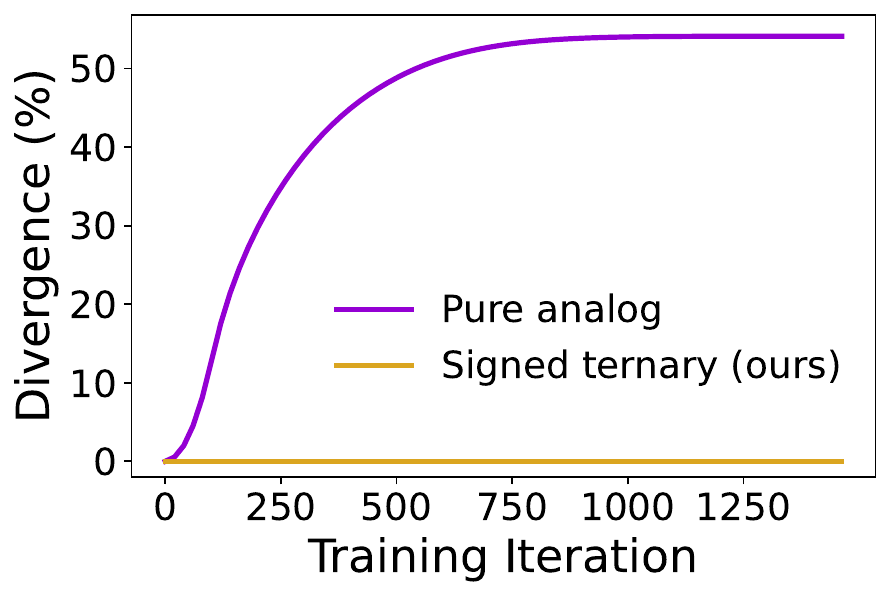}
\caption{\textbf{Photonic averaging is accurate on commercial hardware and supports LLM training.} \textbf{a}, Measured optical loss versus the number of SPLIT PUCs along a fixed 7-PUC path. Each SPLIT adds 3.03~dB loss. \textbf{b}, Four-input averaging using binary encoding, testing all 16 combinations of input symbols. The measured power at each output port, normalized per port, aligns with the expected average, and all received values are classified correctly. \textbf{c}, Four-input averaging using signed ternary encoding, testing 30 input combinations across all possible receiver values. The received powers at all four output ports cluster tightly around the expected average despite finer decision boundaries. Measured lines show a shaded region between the maximum and minimum values recorded across all samples but are hardly visible because the 100 readings at any point cluster within 2.1\% (median, at most 5.9\%) of the spacing between adjacent levels. \textbf{d}, Training loss for Llama-3.2-1B fine-tuning on Alpaca across four A100 GPUs using three different gradient representations, each with 16 symbols/bits per element. Our signed ternary fixed-point encoding closely matches the BF16 digital floating-point baseline, while 16-bit integer quantization increases loss. Each line plots the mean over three random seeds, and shaded regions show $\pm1$ s.d. across seeds. \textbf{e}, Effect of thresholding on training loss. Without discrete detection (``pure analog''), analog noise results in 28.0\% higher training loss and 29.3\% higher validation loss than thresholded detection (our scheme). \textbf{f}, Effect of thresholding on model replica divergence, measured as the mean L2 distance of each GPU's weights from the average, as a percent of the total weight change during fine-tuning. Replicas diverge by 54\% with pure analog detection, whereas thresholding ensures identical replicas.}
\label{fig:overview}
\end{figure*}

\myparab{Optical loss from averaging.}
While computation does not introduce marginal electrical power beyond what is required to program the phase of MZIs, it is not free in the optical domain. In addition to per-PUC routing losses, every SPLIT PUC divides the optical power. We measure this in hardware on the SmartLight processor, finding a per-PUC transfer loss of 0.56~dB (minimum: 0.33~dB; maximum: 0.72~dB). When configured in the SPLIT state, each PUC adds 3.03~dB of attenuation (Fig.~\ref{fig:overview}a), due to the fundamental 3~dB power division required for averaging. Thus, while performing computation in the optical domain does not increase propagation delay or electrical power, the optical signal power reduces with each SPLIT stage. These accumulated losses ultimately bound the number of reduction stages and therefore the scale of computation in the mesh. We analyze these scaling limits using an analytical model.

\myparab{Accuracy of photonic averaging.}
We experimentally validate the accuracy of multi-input photonic averaging using four independent laser inputs that feed into the SmartLight processor. We program the mesh to perform four-input, four-output averaging (Fig.~\ref{fig:mesh}b). We consider both the standard representation of binary input symbols ($a_i \in \{0,1\}$) and a novel representation that uses signed ternary symbols ($a_i \in \{-1,0,+1\}$). Each $a_i$ value is transmitted as an optical intensity level, and the received optical intensity reflects the average value across inputs (Methods). For each combination of transmitted symbols across inputs, we collect 100 measurements per output port and compare the measured optical power to the expected arithmetic mean. Using binary encoding with four inputs, all four measured outputs closely reflect the theoretical mean, and all 16 possible combinations of input symbols fall within the correct decision thresholds, resulting in no errors in the averaged symbols (Fig.~\ref{fig:overview}b). The level spacing in this case is $\Delta = 1/4$. Further, the near-symmetric responses across all output ports confirm that the butterfly circuit enables consistent averaging.

For our signed ternary scheme, the effective level spacing reduces to $\Delta = 1/8$, thereby tightening noise margins. Despite this, the measured outputs across all four ports cluster tightly around the expected mean for 30 input combinations, with a maximum per-combination standard deviation of $4.6\times10^{-4}$~mW and no misclassifications of the averaged symbol across all 12,000 readings (Fig.~\ref{fig:overview}c). In fact, the measurement that is closest to its threshold is still 0.09 spacings away.

\myparab{Signed averaging from unsigned intensity.}
The SPLIT PUC averages optical intensities, which are non-negative, yet distributed gradient reduction requires averaging \emph{signed} values. Our scheme resolves this tension at the encoding layer by using an affine map between each symbol and the optical power that is launched.
In-network optical computation with multiple independent inputs requires transmitting data as \emph{fixed-point} values because input values across devices must share the same base exponent in order to leverage symbol-by-symbol analog averaging. As a result, we represent each gradient $x^{(d)}$ on device $d$ as a fixed-point sequence of $L$ signed ternary symbols $a_i^{(d)} \in \{-1, 0, +1\}$, so that
\begin{equation}
x^{(d)} = \sum_{i=1}^{L} a_i^{(d)}\,2^{i-k},
\end{equation}
where $k$ sets the range/precision trade-off (larger $k$ reduces range while increasing precision). Each symbol corresponds to a three-level launch power through the mapping
\begin{equation}
P_{\mathrm{tx}}(a)=\frac{\Pzero}{2}(a+1),
\qquad a \in \{-1, 0, +1\}.
\label{eq:ptx}
\end{equation}
A $+1$ symbol corresponds to full launch power $\Pzero$, a $0$ symbol to $\Pzero/2$, and a $-1$ symbol to zero optical power. These non-negative intensities are then averaged by the mesh, symbol by symbol. Because averaging commutes with any affine transformation, \ie $\mathrm{mean}(\alpha a + \beta) = \alpha\,\mathrm{mean}(a) + \beta$, we obtain the mean symbol value across inputs by applying the inverse mapping at the detector:
\begin{equation}
b_i = \frac{1}{N}\sum_{d=1}^{N} a_i^{(d)} \in \left\{-1,\,-1+\tfrac{1}{N},\,\ldots,\,+1\right\}.
\end{equation}
The receiver classifies each $b_i$ to the nearest of the $2N{+}1$ representable levels and then reassembles the averaged gradient as $\bar{x} = \sum_{i=1}^{L} b_i\,2^{i-k}$. 

Our encoding does not require signed optical weights, phase coherence across inputs, or coherent detection. Moreover, it naturally handles signed values because averaging (like summation) commutes with the offset-and-scale encoding used. 

\myparab{Gradient reduction in distributed training.}
To demonstrate that passive photonic averaging translates to a practical workload, we emulate it for distributed gradient averaging in ML training, which relies on the \allreduce collective to synchronize model state across GPUs in every step of data-parallel training~\cite{data-parallelism}. After averaging gradient elements in software, each GPU decomposes the gradient into the 16-symbol (``bit'') sequence of our encoding. Then, we sample from our hardware measurements at the corresponding averaged level after nearest-level detection (Methods) to obtain the emulated value of that symbol and reassemble the gradient using the emulated values.

\myparab{Matching the digital baseline.}
We evaluate the impact of our encoding scheme on data-parallel fine-tuning~\cite{wang2023self} of the Llama-3.2-1B LLM~\cite{grattafiori2024llama} on the Alpaca instruction-tuning dataset~\cite{alpaca} across four 40~GB NVIDIA A100 GPUs. We compare three schemes that each use 16 symbols/bits per gradient element: (1)~BF16, the standard digital floating-point baseline; (2)~our signed fixed-point encoding with $L=16, k=10$; and (3)~16-bit integer quantization in binary~\cite{wu2025optical}. While all three converge (Fig.~\ref{fig:overview}d), our fixed-point encoding exhibits lower training loss than integer quantization because it offers finer-grained precision over the same range. Unlike our discrete-detection method that ensures model replicas are consistent, pure analog averaging causes the four model replicas to diverge and increases validation loss by 29\% (Figs.~\ref{fig:overview}e,f).

\myparab{Faster collective communication.}
Since the mesh computes the average \emph{during} optical transmission, the collective operation reduces to the minimum possible data movement: for an $S$-byte \allreduce across $N$ nodes, the communication time is simply $\alpha + S\beta'$ (one latency plus one full-bandwidth transfer), where $\alpha$ is the latency and $\beta'$ is the inverse bandwidth when the interconnect is also used for computation. In contrast, a ring \allreduce requires $2(N{-}1)\alpha + 2\frac{N{-}1}{N}S\beta + \frac{N{-}1}{N}S\gamma$ and recursive halving-doubling requires $2\log_2 N\,(\alpha + r) + 2\frac{N{-}1}{N}S\beta + \frac{N{-}1}{N}S\gamma$~\cite{thakur2005optimization}, where $\beta$ is the inverse bandwidth, $\gamma$ is the per-byte computation cost, and $r$ is the reconfiguration overhead (incurred only for recursive halving-doubling, which requires reconfiguring circuits in every round). Photonic averaging thus replaces multiple rounds of interleaved communication and local computation with a single transfer of $S$ bytes, eliminating the $O(N)$ or $O(\log{N})$ communication rounds and the roughly $2\times$ data volume of conventional \allreduce algorithms.

\myparab{Energy advantage over electrical in-network reduction.}
We compare photonic averaging to today's state-of-the-art technique for electrical in-network reduction, NVIDIA's Scalable Hierarchical Aggregation and Reduction Protocol (SHARP)~\cite{graham2016sharpin}. SHARP eliminates the multiple communication rounds in collectives by integrating arithmetic logic units (ALUs) and buffers into the switch, enabling in-network reduction. However, every switch hop incurs the full electrical switch pipeline, consisting of an ingress SerDes to deserialize the signal from the optical link, a buffer to process packets, ALUs to perform computation, and an egress SerDes to transmit the result to the optical link. This entire electrical pipeline costs 20--30~pJ per bit~\cite{cheng2018photonic}. State-of-the-art long-reach PAM-4 SerDes consume 4.6~pJ/bit per lane at 112~Gb/s in 5~nm FinFET~\cite{park2023serdes} and 6~pJ/bit at 116~Gb/s in 7~nm~\cite{lacroix2021serdes}. As a result, each O--E--O domain conversion per switch hop adds 4.6--6~pJ/bit. However, the arithmetic itself is relatively small because each 32-bit floating-point addition costs under 1~pJ~\cite{horowitz2014energy}, so the energy cost of electrical in-network reduction is dominated by O--E--O conversions and packet processing pipelines.

Photonic averaging in the PIP mesh eliminates this processing pipeline, enabling \emph{passive} computation that emerges intrinsically from recursive intensity averaging with SPLIT PUCs. As a result, our technique does not require any active logic, a clock, or additional energy for these elements while also eliminating the O--E--O conversion per switch hop. The heater current required for a SPLIT PUC ($\phi=\pi/2$) is similar to that used for routing (\ie BAR with $\phi=\pi$, CROSS with $\phi=0$). However, each averaging stage in the butterfly network halves the optical power, and there are $\log_2{N}$ averaging stages for $N$ inputs (Fig.~\ref{fig:overview}a). As a result, the launch power must increase as $N$ grows to ensure that received levels exceed the detector threshold. Given launch power $P_0$, wall-plug efficiency $\eta$, and bit rate $B$, the laser energy per bit is $P_0/(\eta B)$~\cite{cheng2018photonic}. Thus, 1~mW launch power at 100~Gb/s and $\eta=10\%$ yields 0.1~pJ/bit, which is $\sim 8\times$ the heater energy per PUC and only reaches the energy cost of a single SerDes crossing by $N\approx 23$--$30$. Table~\ref{tab:energy} provides a comprehensive comparison of energy costs between electrical in-network computation and our method. We also design an analytical model to quantify when the laser energy needed to guarantee accurate decoding at the receiver becomes comparable to that of electrical conversion.

\begin{table}[t]
\caption{Energy per bit of electrical in-network reduction vs. photonic computation-in-transit, per network hop. In the electrical column, the packet-pipeline row is the remainder of the total after accounting for SerDes. Photonic values are for our four-input averaging circuit ($N=4$), with heater power (41.31~mW) from Table~\ref{tab:heater}, over four 100~Gb/s inputs. The laser energy assumes 1~mW launch, 100~Gb/s, and 10\% wall-plug efficiency. We omit domain conversion at endpoints because it is common to both.}\label{tab:energy}
\centering
\begin{tabular}{l l l}
\toprule
\textbf{Component} & \textbf{Electrical (SHARP)} & \textbf{Photonic (this work)} \\
\midrule
Ingress SerDes (O--E)~\cite{park2023serdes,lacroix2021serdes} & ${\sim}2$--$3$~pJ/bit & Not required \\
Packet pipeline and crossbar~\cite{cheng2018photonic} & ${\sim}14$--$25$~pJ/bit & Not required \\
Reduction arithmetic~\cite{horowitz2014energy}   & ${\sim}0.03$~pJ/bit           & Passive, 0~pJ/bit \\
Egress SerDes (E--O)~\cite{park2023serdes,lacroix2021serdes}  & ${\sim}2$--$3$~pJ/bit & Not required \\
PUC heaters (33 PUCs)                             & ---                     & ${\sim}0.1$~pJ/bit \\
Laser energy for averaging loss~\cite{cheng2018photonic} & ---              & ${\sim}0.1N = 0.4$~pJ/bit \\
\midrule
\textbf{Total per hop}~\cite{cheng2018photonic}  & $20$--$30$~pJ/bit       & ${\sim}0.5$~pJ/bit \\
\botrule
\end{tabular}
\end{table}

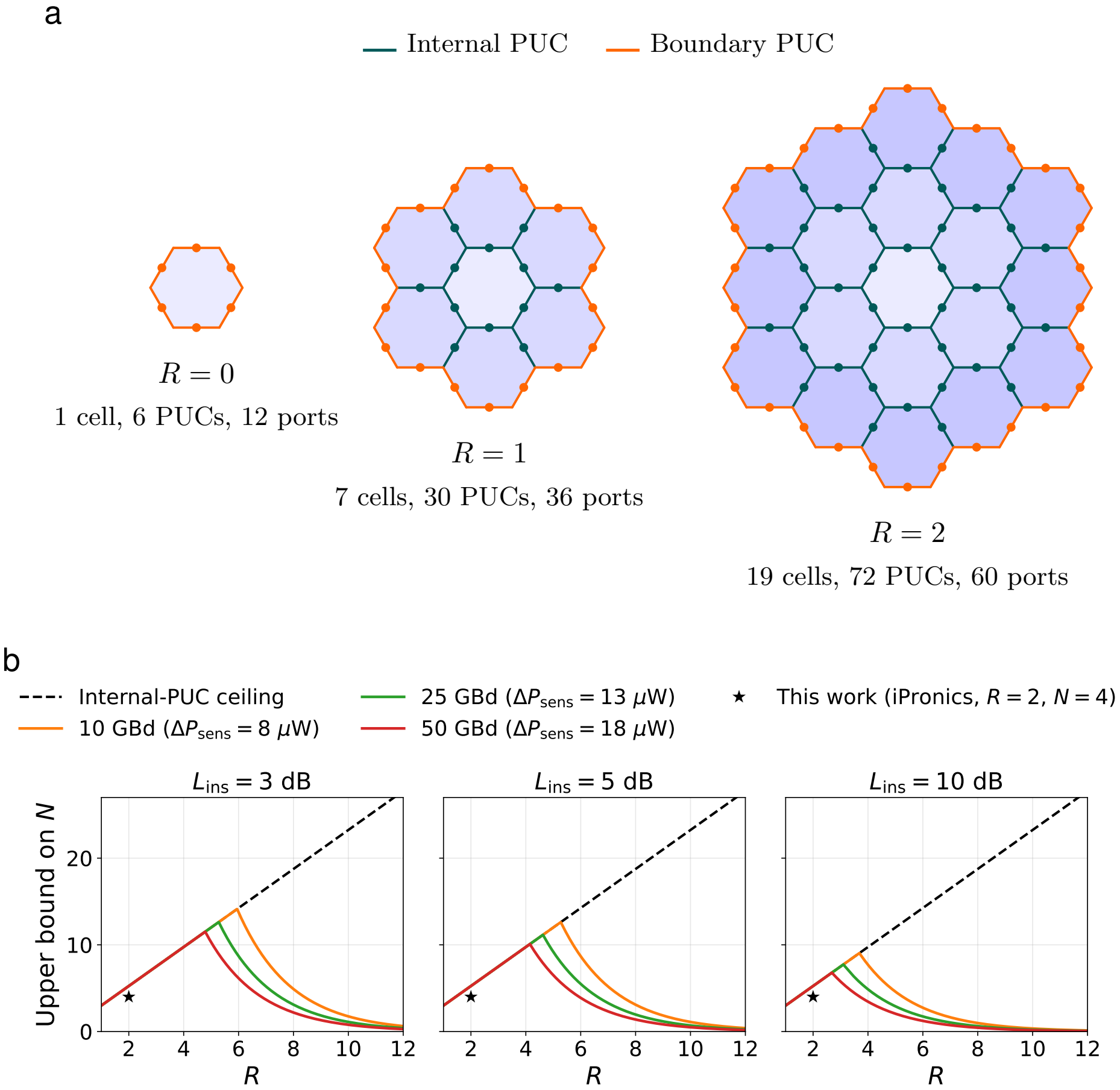
\begin{figure*}[t]
\centering
\def\pnlb#1#2{\sbox1{#2}\raisebox{-\ht1}{\usebox1\llap{\makebox[\wd1][l]{\raisebox{\ht1}{\fontfamily{phv}\fontsize{10}{12}\selectfont #1}}}}}%
\pnlb{a}{\resizebox{0.88\textwidth}{!}{%
\begin{tikzpicture}[
    meshR0/.style={fill=blue!8},
    meshR1/.style={fill=blue!15},
    meshR2/.style={fill=blue!22},
    intedge/.style={draw=teal!70!black, line width=0.8pt, line cap=round},
    bndedge/.style={draw=orange!80!red, line width=0.8pt, line cap=round},
    intdot/.style={teal!70!black},
    bnddot/.style={orange!80!red},
    vertdot/.style={black!70},
]
    \fill[meshR0] (0.5500,0.0000) -- (0.2750,0.4763) -- (-0.2750,0.4763) -- (-0.5500,0.0000) -- (-0.2750,-0.4763) -- (0.2750,-0.4763) -- cycle;
    \draw[bndedge] (0.5500,0.0000) -- (0.2750,0.4763);
    \draw[bndedge] (0.2750,0.4763) -- (-0.2750,0.4763);
    \draw[bndedge] (-0.2750,0.4763) -- (-0.5500,0.0000);
    \draw[bndedge] (-0.5500,0.0000) -- (-0.2750,-0.4763);
    \draw[bndedge] (-0.2750,-0.4763) -- (0.2750,-0.4763);
    \draw[bndedge] (0.2750,-0.4763) -- (0.5500,0.0000);
    \fill[bnddot] (0.4125,0.2382) circle (1.5pt);
    \fill[bnddot] (0.0000,0.4763) circle (1.5pt);
    \fill[bnddot] (-0.4125,0.2382) circle (1.5pt);
    \fill[bnddot] (-0.4125,-0.2382) circle (1.5pt);
    \fill[bnddot] (-0.0000,-0.4763) circle (1.5pt);
    \fill[bnddot] (0.4125,-0.2382) circle (1.5pt);
    \node[below,font=\normalsize] at (0.000,-0.770) {$R=0$};
    \node[below,font=\scriptsize] at (0.000,-1.300) {1 cell, 6 PUCs, 12 ports};
    \fill[meshR1] (3.2250,-0.4763) -- (2.9500,0.0000) -- (2.4000,0.0000) -- (2.1250,-0.4763) -- (2.4000,-0.9526) -- (2.9500,-0.9526) -- cycle;
    \fill[meshR1] (3.2250,0.4763) -- (2.9500,0.9526) -- (2.4000,0.9526) -- (2.1250,0.4763) -- (2.4000,0.0000) -- (2.9500,-0.0000) -- cycle;
    \fill[meshR1] (4.0500,-0.9526) -- (3.7750,-0.4763) -- (3.2250,-0.4763) -- (2.9500,-0.9526) -- (3.2250,-1.4289) -- (3.7750,-1.4289) -- cycle;
    \fill[meshR0] (4.0500,0.0000) -- (3.7750,0.4763) -- (3.2250,0.4763) -- (2.9500,0.0000) -- (3.2250,-0.4763) -- (3.7750,-0.4763) -- cycle;
    \fill[meshR1] (4.0500,0.9526) -- (3.7750,1.4289) -- (3.2250,1.4289) -- (2.9500,0.9526) -- (3.2250,0.4763) -- (3.7750,0.4763) -- cycle;
    \fill[meshR1] (4.8750,-0.4763) -- (4.6000,0.0000) -- (4.0500,0.0000) -- (3.7750,-0.4763) -- (4.0500,-0.9526) -- (4.6000,-0.9526) -- cycle;
    \fill[meshR1] (4.8750,0.4763) -- (4.6000,0.9526) -- (4.0500,0.9526) -- (3.7750,0.4763) -- (4.0500,0.0000) -- (4.6000,-0.0000) -- cycle;
    \draw[intedge] (3.2250,-0.4763) -- (2.9500,0.0000);
    \draw[intedge] (2.9500,0.0000) -- (2.4000,0.0000);
    \draw[intedge] (2.9500,-0.9526) -- (3.2250,-0.4763);
    \draw[intedge] (3.2250,0.4763) -- (2.9500,0.9526);
    \draw[intedge] (2.9500,-0.0000) -- (3.2250,0.4763);
    \draw[intedge] (4.0500,-0.9526) -- (3.7750,-0.4763);
    \draw[intedge] (3.7750,-0.4763) -- (3.2250,-0.4763);
    \draw[intedge] (4.0500,0.0000) -- (3.7750,0.4763);
    \draw[intedge] (3.7750,0.4763) -- (3.2250,0.4763);
    \draw[intedge] (3.7750,-0.4763) -- (4.0500,0.0000);
    \draw[intedge] (3.7750,0.4763) -- (4.0500,0.9526);
    \draw[intedge] (4.6000,0.0000) -- (4.0500,0.0000);
    \draw[bndedge] (2.4000,0.0000) -- (2.1250,-0.4763);
    \draw[bndedge] (2.1250,-0.4763) -- (2.4000,-0.9526);
    \draw[bndedge] (2.4000,-0.9526) -- (2.9500,-0.9526);
    \draw[bndedge] (2.9500,0.9526) -- (2.4000,0.9526);
    \draw[bndedge] (2.4000,0.9526) -- (2.1250,0.4763);
    \draw[bndedge] (2.1250,0.4763) -- (2.4000,0.0000);
    \draw[bndedge] (2.9500,-0.9526) -- (3.2250,-1.4289);
    \draw[bndedge] (3.2250,-1.4289) -- (3.7750,-1.4289);
    \draw[bndedge] (3.7750,-1.4289) -- (4.0500,-0.9526);
    \draw[bndedge] (4.0500,0.9526) -- (3.7750,1.4289);
    \draw[bndedge] (3.7750,1.4289) -- (3.2250,1.4289);
    \draw[bndedge] (3.2250,1.4289) -- (2.9500,0.9526);
    \draw[bndedge] (4.8750,-0.4763) -- (4.6000,0.0000);
    \draw[bndedge] (4.0500,-0.9526) -- (4.6000,-0.9526);
    \draw[bndedge] (4.6000,-0.9526) -- (4.8750,-0.4763);
    \draw[bndedge] (4.8750,0.4763) -- (4.6000,0.9526);
    \draw[bndedge] (4.6000,0.9526) -- (4.0500,0.9526);
    \draw[bndedge] (4.6000,-0.0000) -- (4.8750,0.4763);
    \fill[intdot] (3.0875,-0.2382) circle (1.5pt);
    \fill[intdot] (2.6750,0.0000) circle (1.5pt);
    \fill[intdot] (3.0875,-0.7145) circle (1.5pt);
    \fill[intdot] (3.0875,0.7145) circle (1.5pt);
    \fill[intdot] (3.0875,0.2382) circle (1.5pt);
    \fill[intdot] (3.9125,-0.7145) circle (1.5pt);
    \fill[intdot] (3.5000,-0.4763) circle (1.5pt);
    \fill[intdot] (3.9125,0.2382) circle (1.5pt);
    \fill[intdot] (3.5000,0.4763) circle (1.5pt);
    \fill[intdot] (3.9125,-0.2382) circle (1.5pt);
    \fill[intdot] (3.9125,0.7145) circle (1.5pt);
    \fill[intdot] (4.3250,0.0000) circle (1.5pt);
    \fill[bnddot] (2.2625,-0.2382) circle (1.5pt);
    \fill[bnddot] (2.2625,-0.7145) circle (1.5pt);
    \fill[bnddot] (2.6750,-0.9526) circle (1.5pt);
    \fill[bnddot] (2.6750,0.9526) circle (1.5pt);
    \fill[bnddot] (2.2625,0.7145) circle (1.5pt);
    \fill[bnddot] (2.2625,0.2382) circle (1.5pt);
    \fill[bnddot] (3.0875,-1.1908) circle (1.5pt);
    \fill[bnddot] (3.5000,-1.4289) circle (1.5pt);
    \fill[bnddot] (3.9125,-1.1908) circle (1.5pt);
    \fill[bnddot] (3.9125,1.1908) circle (1.5pt);
    \fill[bnddot] (3.5000,1.4289) circle (1.5pt);
    \fill[bnddot] (3.0875,1.1908) circle (1.5pt);
    \fill[bnddot] (4.7375,-0.2382) circle (1.5pt);
    \fill[bnddot] (4.3250,-0.9526) circle (1.5pt);
    \fill[bnddot] (4.7375,-0.7145) circle (1.5pt);
    \fill[bnddot] (4.7375,0.7145) circle (1.5pt);
    \fill[bnddot] (4.3250,0.9526) circle (1.5pt);
    \fill[bnddot] (4.7375,0.2382) circle (1.5pt);
    \node[below,font=\normalsize] at (3.500,-1.723) {$R=1$};
    \node[below,font=\scriptsize] at (3.500,-2.253) {7 cells, 30 PUCs, 36 ports};
    \fill[meshR2] (7.4000,-0.9526) -- (7.1250,-0.4763) -- (6.5750,-0.4763) -- (6.3000,-0.9526) -- (6.5750,-1.4289) -- (7.1250,-1.4289) -- cycle;
    \fill[meshR2] (7.4000,0.0000) -- (7.1250,0.4763) -- (6.5750,0.4763) -- (6.3000,0.0000) -- (6.5750,-0.4763) -- (7.1250,-0.4763) -- cycle;
    \fill[meshR2] (7.4000,0.9526) -- (7.1250,1.4289) -- (6.5750,1.4289) -- (6.3000,0.9526) -- (6.5750,0.4763) -- (7.1250,0.4763) -- cycle;
    \fill[meshR2] (8.2250,-1.4289) -- (7.9500,-0.9526) -- (7.4000,-0.9526) -- (7.1250,-1.4289) -- (7.4000,-1.9053) -- (7.9500,-1.9053) -- cycle;
    \fill[meshR1] (8.2250,-0.4763) -- (7.9500,0.0000) -- (7.4000,0.0000) -- (7.1250,-0.4763) -- (7.4000,-0.9526) -- (7.9500,-0.9526) -- cycle;
    \fill[meshR1] (8.2250,0.4763) -- (7.9500,0.9526) -- (7.4000,0.9526) -- (7.1250,0.4763) -- (7.4000,0.0000) -- (7.9500,-0.0000) -- cycle;
    \fill[meshR2] (8.2250,1.4289) -- (7.9500,1.9053) -- (7.4000,1.9053) -- (7.1250,1.4289) -- (7.4000,0.9526) -- (7.9500,0.9526) -- cycle;
    \fill[meshR2] (9.0500,-1.9053) -- (8.7750,-1.4289) -- (8.2250,-1.4289) -- (7.9500,-1.9053) -- (8.2250,-2.3816) -- (8.7750,-2.3816) -- cycle;
    \fill[meshR1] (9.0500,-0.9526) -- (8.7750,-0.4763) -- (8.2250,-0.4763) -- (7.9500,-0.9526) -- (8.2250,-1.4289) -- (8.7750,-1.4289) -- cycle;
    \fill[meshR0] (9.0500,0.0000) -- (8.7750,0.4763) -- (8.2250,0.4763) -- (7.9500,0.0000) -- (8.2250,-0.4763) -- (8.7750,-0.4763) -- cycle;
    \fill[meshR1] (9.0500,0.9526) -- (8.7750,1.4289) -- (8.2250,1.4289) -- (7.9500,0.9526) -- (8.2250,0.4763) -- (8.7750,0.4763) -- cycle;
    \fill[meshR2] (9.0500,1.9053) -- (8.7750,2.3816) -- (8.2250,2.3816) -- (7.9500,1.9053) -- (8.2250,1.4289) -- (8.7750,1.4289) -- cycle;
    \fill[meshR2] (9.8750,-1.4289) -- (9.6000,-0.9526) -- (9.0500,-0.9526) -- (8.7750,-1.4289) -- (9.0500,-1.9053) -- (9.6000,-1.9053) -- cycle;
    \fill[meshR1] (9.8750,-0.4763) -- (9.6000,0.0000) -- (9.0500,0.0000) -- (8.7750,-0.4763) -- (9.0500,-0.9526) -- (9.6000,-0.9526) -- cycle;
    \fill[meshR1] (9.8750,0.4763) -- (9.6000,0.9526) -- (9.0500,0.9526) -- (8.7750,0.4763) -- (9.0500,0.0000) -- (9.6000,-0.0000) -- cycle;
    \fill[meshR2] (9.8750,1.4289) -- (9.6000,1.9053) -- (9.0500,1.9053) -- (8.7750,1.4289) -- (9.0500,0.9526) -- (9.6000,0.9526) -- cycle;
    \fill[meshR2] (10.7000,-0.9526) -- (10.4250,-0.4763) -- (9.8750,-0.4763) -- (9.6000,-0.9526) -- (9.8750,-1.4289) -- (10.4250,-1.4289) -- cycle;
    \fill[meshR2] (10.7000,0.0000) -- (10.4250,0.4763) -- (9.8750,0.4763) -- (9.6000,0.0000) -- (9.8750,-0.4763) -- (10.4250,-0.4763) -- cycle;
    \fill[meshR2] (10.7000,0.9526) -- (10.4250,1.4289) -- (9.8750,1.4289) -- (9.6000,0.9526) -- (9.8750,0.4763) -- (10.4250,0.4763) -- cycle;
    \draw[intedge] (7.4000,-0.9526) -- (7.1250,-0.4763);
    \draw[intedge] (7.1250,-0.4763) -- (6.5750,-0.4763);
    \draw[intedge] (7.1250,-1.4289) -- (7.4000,-0.9526);
    \draw[intedge] (7.4000,0.0000) -- (7.1250,0.4763);
    \draw[intedge] (7.1250,0.4763) -- (6.5750,0.4763);
    \draw[intedge] (7.1250,-0.4763) -- (7.4000,0.0000);
    \draw[intedge] (7.4000,0.9526) -- (7.1250,1.4289);
    \draw[intedge] (7.1250,0.4763) -- (7.4000,0.9526);
    \draw[intedge] (8.2250,-1.4289) -- (7.9500,-0.9526);
    \draw[intedge] (7.9500,-0.9526) -- (7.4000,-0.9526);
    \draw[intedge] (7.9500,-1.9053) -- (8.2250,-1.4289);
    \draw[intedge] (8.2250,-0.4763) -- (7.9500,0.0000);
    \draw[intedge] (7.9500,0.0000) -- (7.4000,0.0000);
    \draw[intedge] (7.9500,-0.9526) -- (8.2250,-0.4763);
    \draw[intedge] (8.2250,0.4763) -- (7.9500,0.9526);
    \draw[intedge] (7.9500,0.9526) -- (7.4000,0.9526);
    \draw[intedge] (7.9500,-0.0000) -- (8.2250,0.4763);
    \draw[intedge] (8.2250,1.4289) -- (7.9500,1.9053);
    \draw[intedge] (7.9500,0.9526) -- (8.2250,1.4289);
    \draw[intedge] (9.0500,-1.9053) -- (8.7750,-1.4289);
    \draw[intedge] (8.7750,-1.4289) -- (8.2250,-1.4289);
    \draw[intedge] (9.0500,-0.9526) -- (8.7750,-0.4763);
    \draw[intedge] (8.7750,-0.4763) -- (8.2250,-0.4763);
    \draw[intedge] (8.7750,-1.4289) -- (9.0500,-0.9526);
    \draw[intedge] (9.0500,0.0000) -- (8.7750,0.4763);
    \draw[intedge] (8.7750,0.4763) -- (8.2250,0.4763);
    \draw[intedge] (8.7750,-0.4763) -- (9.0500,0.0000);
    \draw[intedge] (9.0500,0.9526) -- (8.7750,1.4289);
    \draw[intedge] (8.7750,1.4289) -- (8.2250,1.4289);
    \draw[intedge] (8.7750,0.4763) -- (9.0500,0.9526);
    \draw[intedge] (8.7750,1.4289) -- (9.0500,1.9053);
    \draw[intedge] (9.8750,-1.4289) -- (9.6000,-0.9526);
    \draw[intedge] (9.6000,-0.9526) -- (9.0500,-0.9526);
    \draw[intedge] (9.8750,-0.4763) -- (9.6000,0.0000);
    \draw[intedge] (9.6000,0.0000) -- (9.0500,0.0000);
    \draw[intedge] (9.6000,-0.9526) -- (9.8750,-0.4763);
    \draw[intedge] (9.8750,0.4763) -- (9.6000,0.9526);
    \draw[intedge] (9.6000,0.9526) -- (9.0500,0.9526);
    \draw[intedge] (9.6000,-0.0000) -- (9.8750,0.4763);
    \draw[intedge] (9.6000,0.9526) -- (9.8750,1.4289);
    \draw[intedge] (10.4250,-0.4763) -- (9.8750,-0.4763);
    \draw[intedge] (10.4250,0.4763) -- (9.8750,0.4763);
    \draw[bndedge] (6.5750,-0.4763) -- (6.3000,-0.9526);
    \draw[bndedge] (6.3000,-0.9526) -- (6.5750,-1.4289);
    \draw[bndedge] (6.5750,-1.4289) -- (7.1250,-1.4289);
    \draw[bndedge] (6.5750,0.4763) -- (6.3000,0.0000);
    \draw[bndedge] (6.3000,0.0000) -- (6.5750,-0.4763);
    \draw[bndedge] (7.1250,1.4289) -- (6.5750,1.4289);
    \draw[bndedge] (6.5750,1.4289) -- (6.3000,0.9526);
    \draw[bndedge] (6.3000,0.9526) -- (6.5750,0.4763);
    \draw[bndedge] (7.1250,-1.4289) -- (7.4000,-1.9053);
    \draw[bndedge] (7.4000,-1.9053) -- (7.9500,-1.9053);
    \draw[bndedge] (7.9500,1.9053) -- (7.4000,1.9053);
    \draw[bndedge] (7.4000,1.9053) -- (7.1250,1.4289);
    \draw[bndedge] (7.9500,-1.9053) -- (8.2250,-2.3816);
    \draw[bndedge] (8.2250,-2.3816) -- (8.7750,-2.3816);
    \draw[bndedge] (8.7750,-2.3816) -- (9.0500,-1.9053);
    \draw[bndedge] (9.0500,1.9053) -- (8.7750,2.3816);
    \draw[bndedge] (8.7750,2.3816) -- (8.2250,2.3816);
    \draw[bndedge] (8.2250,2.3816) -- (7.9500,1.9053);
    \draw[bndedge] (9.0500,-1.9053) -- (9.6000,-1.9053);
    \draw[bndedge] (9.6000,-1.9053) -- (9.8750,-1.4289);
    \draw[bndedge] (9.8750,1.4289) -- (9.6000,1.9053);
    \draw[bndedge] (9.6000,1.9053) -- (9.0500,1.9053);
    \draw[bndedge] (10.7000,-0.9526) -- (10.4250,-0.4763);
    \draw[bndedge] (9.8750,-1.4289) -- (10.4250,-1.4289);
    \draw[bndedge] (10.4250,-1.4289) -- (10.7000,-0.9526);
    \draw[bndedge] (10.7000,0.0000) -- (10.4250,0.4763);
    \draw[bndedge] (10.4250,-0.4763) -- (10.7000,0.0000);
    \draw[bndedge] (10.7000,0.9526) -- (10.4250,1.4289);
    \draw[bndedge] (10.4250,1.4289) -- (9.8750,1.4289);
    \draw[bndedge] (10.4250,0.4763) -- (10.7000,0.9526);
    \fill[intdot] (7.2625,-0.7145) circle (1.5pt);
    \fill[intdot] (6.8500,-0.4763) circle (1.5pt);
    \fill[intdot] (7.2625,-1.1908) circle (1.5pt);
    \fill[intdot] (7.2625,0.2382) circle (1.5pt);
    \fill[intdot] (6.8500,0.4763) circle (1.5pt);
    \fill[intdot] (7.2625,-0.2382) circle (1.5pt);
    \fill[intdot] (7.2625,1.1908) circle (1.5pt);
    \fill[intdot] (7.2625,0.7145) circle (1.5pt);
    \fill[intdot] (8.0875,-1.1908) circle (1.5pt);
    \fill[intdot] (7.6750,-0.9526) circle (1.5pt);
    \fill[intdot] (8.0875,-1.6671) circle (1.5pt);
    \fill[intdot] (8.0875,-0.2382) circle (1.5pt);
    \fill[intdot] (7.6750,0.0000) circle (1.5pt);
    \fill[intdot] (8.0875,-0.7145) circle (1.5pt);
    \fill[intdot] (8.0875,0.7145) circle (1.5pt);
    \fill[intdot] (7.6750,0.9526) circle (1.5pt);
    \fill[intdot] (8.0875,0.2382) circle (1.5pt);
    \fill[intdot] (8.0875,1.6671) circle (1.5pt);
    \fill[intdot] (8.0875,1.1908) circle (1.5pt);
    \fill[intdot] (8.9125,-1.6671) circle (1.5pt);
    \fill[intdot] (8.5000,-1.4289) circle (1.5pt);
    \fill[intdot] (8.9125,-0.7145) circle (1.5pt);
    \fill[intdot] (8.5000,-0.4763) circle (1.5pt);
    \fill[intdot] (8.9125,-1.1908) circle (1.5pt);
    \fill[intdot] (8.9125,0.2382) circle (1.5pt);
    \fill[intdot] (8.5000,0.4763) circle (1.5pt);
    \fill[intdot] (8.9125,-0.2382) circle (1.5pt);
    \fill[intdot] (8.9125,1.1908) circle (1.5pt);
    \fill[intdot] (8.5000,1.4289) circle (1.5pt);
    \fill[intdot] (8.9125,0.7145) circle (1.5pt);
    \fill[intdot] (8.9125,1.6671) circle (1.5pt);
    \fill[intdot] (9.7375,-1.1908) circle (1.5pt);
    \fill[intdot] (9.3250,-0.9526) circle (1.5pt);
    \fill[intdot] (9.7375,-0.2382) circle (1.5pt);
    \fill[intdot] (9.3250,0.0000) circle (1.5pt);
    \fill[intdot] (9.7375,-0.7145) circle (1.5pt);
    \fill[intdot] (9.7375,0.7145) circle (1.5pt);
    \fill[intdot] (9.3250,0.9526) circle (1.5pt);
    \fill[intdot] (9.7375,0.2382) circle (1.5pt);
    \fill[intdot] (9.7375,1.1908) circle (1.5pt);
    \fill[intdot] (10.1500,-0.4763) circle (1.5pt);
    \fill[intdot] (10.1500,0.4763) circle (1.5pt);
    \fill[bnddot] (6.4375,-0.7145) circle (1.5pt);
    \fill[bnddot] (6.4375,-1.1908) circle (1.5pt);
    \fill[bnddot] (6.8500,-1.4289) circle (1.5pt);
    \fill[bnddot] (6.4375,0.2382) circle (1.5pt);
    \fill[bnddot] (6.4375,-0.2382) circle (1.5pt);
    \fill[bnddot] (6.8500,1.4289) circle (1.5pt);
    \fill[bnddot] (6.4375,1.1908) circle (1.5pt);
    \fill[bnddot] (6.4375,0.7145) circle (1.5pt);
    \fill[bnddot] (7.2625,-1.6671) circle (1.5pt);
    \fill[bnddot] (7.6750,-1.9053) circle (1.5pt);
    \fill[bnddot] (7.6750,1.9053) circle (1.5pt);
    \fill[bnddot] (7.2625,1.6671) circle (1.5pt);
    \fill[bnddot] (8.0875,-2.1434) circle (1.5pt);
    \fill[bnddot] (8.5000,-2.3816) circle (1.5pt);
    \fill[bnddot] (8.9125,-2.1434) circle (1.5pt);
    \fill[bnddot] (8.9125,2.1434) circle (1.5pt);
    \fill[bnddot] (8.5000,2.3816) circle (1.5pt);
    \fill[bnddot] (8.0875,2.1434) circle (1.5pt);
    \fill[bnddot] (9.3250,-1.9053) circle (1.5pt);
    \fill[bnddot] (9.7375,-1.6671) circle (1.5pt);
    \fill[bnddot] (9.7375,1.6671) circle (1.5pt);
    \fill[bnddot] (9.3250,1.9053) circle (1.5pt);
    \fill[bnddot] (10.5625,-0.7145) circle (1.5pt);
    \fill[bnddot] (10.1500,-1.4289) circle (1.5pt);
    \fill[bnddot] (10.5625,-1.1908) circle (1.5pt);
    \fill[bnddot] (10.5625,0.2382) circle (1.5pt);
    \fill[bnddot] (10.5625,-0.2382) circle (1.5pt);
    \fill[bnddot] (10.5625,1.1908) circle (1.5pt);
    \fill[bnddot] (10.1500,1.4289) circle (1.5pt);
    \fill[bnddot] (10.5625,0.7145) circle (1.5pt);
    \node[below,font=\normalsize] at (8.500,-2.675) {$R=2$};
    \node[below,font=\scriptsize] at (8.500,-3.205) {19 cells, 72 PUCs, 60 ports};
    \node[anchor=center,font=\scriptsize] at (4.8, 2.9) {
        \tikz{\draw[teal!70!black, line width=1pt] (0,0) -- (0.4,0);} Internal PUC \quad
        \tikz{\draw[orange!80!red, line width=1pt] (0,0) -- (0.4,0);} Boundary PUC
    };
\end{tikzpicture}}}
\\[14pt]
\pnlb{b}{\includegraphics[width=0.95\textwidth]{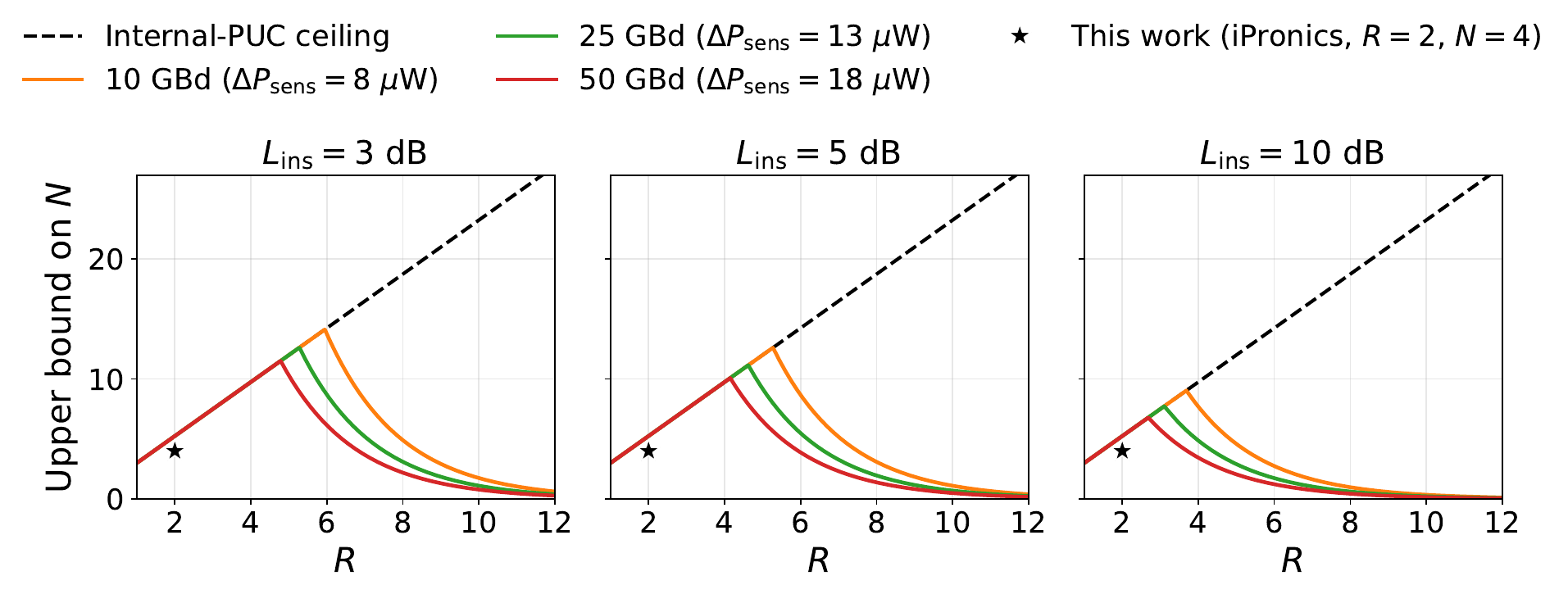}}
\caption{\textbf{Mesh resources and optical loss jointly bound the number of endpoints.} \textbf{a}, Hexagonal PIP meshes for ring counts $R=0$, $R=1$, and $R=2$. Each cell edge is a PUC. Edges shared between cells are internal (teal), while boundary edges (orange) are exclusive to a single cell. Each boundary PUC exposes two waveguide ends, providing $\Kmax$ potential I/O ports. \textbf{b}, Upper bound on feasible $N$ vs. mesh radius $R$ after combining Eq.~\eqref{eq:internalgeneric} with the level-spacing condition $\Delta P_{\mathrm{level}} \ge \Deltasens$. For small meshes, internal PUC availability is the limiting constraint, so the feasible $N$ increases linearly with $R$. As $R$ grows, routing loss reduces the adjacent level spacing at the receiver, causing the multilevel detection bound to bind and the feasible $N$ to decline from its peak.}
\label{fig:n_scaling_vs_R}
\end{figure*}

\myparab{Analytical scaling of computation-in-transit.} The butterfly circuit that enables one-shot reduction also provides key constraints for scaling passive photonic averaging. We provide an analytical model to quantify three ceilings---available I/O ports, internal PUC availability, and receiver intensity-level resolution---that dictate the maximum number of inputs that can be supported with our scheme. For a radius-$R$ hexagonal mesh (Fig.~\ref{fig:n_scaling_vs_R}a, the standard MZI mesh geometry~\cite{perez2017multipurpose}, \eg iPronics SmartLight Processor), the maximum number of ports along the perimeter is
\begin{equation}
\Kmax(R)=24R+12,
\end{equation}
so if each endpoint uses one input and one output port, the number of endpoints ($N$) that can be supported is constrained by available ports:
\begin{equation}
N \le 12R+6.
\label{eq:portconstraint}
\end{equation}

Each of these ports requires a ``boundary'' PUC to expose it. In addition to boundary PUCs, the circuit also must use internal PUCs to route and split light. If $\havg(N,R)$ denotes the average number of internal PUC traversals along an input-to-output path, then the averaging circuit requires
\begin{equation}
N\havg(N,R) \;\lesssim\; 9R^2+3R.
\label{eq:internalgeneric}
\end{equation}
Since input-to-output path lengths depend on the mesh radius $R$, we set $\havg(N,R)\approx cR$, with $c=4$ to capture paths that use the diameter (Methods), and solve for $R$. As a result, the minimum mesh radius required to support $N$ endpoints must grow linearly as $R\gtrsim \frac{cN-3}{9}$.

Each input-to-output path also experiences fixed insertion loss ($\Lins$) to enter the silicon photonic mesh as well as loss per traversed PUC ($\lpuc$) along the path:
\begin{equation}
\Lpath=\Lins+\havg(N,R)\,\lpuc.
\label{eq:lpath}
\end{equation}

Finally, a key constraint is the receiver's intensity detection resolution. For a ternary encoding in which the sender launches equally spaced power levels of $\Pzero$ for a $+1$ symbol, $\Pzero/2$ for a $0$ symbol, and no power for a $-1$ symbol, the spacing between adjacent power levels on the receiver is 
\begin{equation}
\Delta P_{\mathrm{level}}=\frac{\Pzero}{2N}\,10^{-\Lpath/10}.
\label{eq:levelgap}
\end{equation}
We define the detector threshold $\Deltasens$, which is the detector's minimum power resolution, \ie the worst-case resolution between all pairs of adjacent levels. For correct decoding, $\Delta P_{\mathrm{level}} \ge \Deltasens$, so the multilevel detection bound becomes
\begin{equation}
N \le \frac{9}{c^2\,\lpuc}\left[10\log_{10}\!\left(\frac{\Pzero}{2\,\Deltasens}\right) - \Lins + \frac{c\,\lpuc}{3}\right].
\label{eq:detect_mod_3}
\end{equation}
This closed form is an upper bound that overestimates $N$ while the peaks in Fig.~\ref{fig:n_scaling_vs_R}b equal the exact solution from Eq.~\eqref{eq:detect_lambert_method}. Thus, the mesh is constrained both by ports and routing resources and by the resolution between adjacent analog output levels. The latter emerges because the average inherently takes on more values as the number of endpoints grows, and each endpoint is independent, with no knowledge of the others' values for each symbol.

Fig.~\ref{fig:n_scaling_vs_R}b highlights the crossover between topological (\ie PUC availability) and detection constraints. With the measured optical losses from the programmable photonic mesh in our implementation, lower insertion loss and smaller detector thresholds encourage larger meshes, while larger values of either limit the gains. As a result, photonic fabrication alone cannot scale computation-in-transit, which also requires receivers that can effectively discriminate between the increasingly fine-grained multilevel outputs resulting from averaging across a larger set of endpoints.
\section{Discussion}\label{sec:discussion}

We have demonstrated that a programmable photonic mesh can perform collective averaging across multiple endpoints as a passive consequence of optical routing. By operating the Mach--Zehnder interferometer in its balanced state and composing these operations in a butterfly pattern, our scheme enables one-shot analog \allreduce without separate compute elements and without interleaving communication rounds with digital computation. Our experiments on a commercial programmable photonic processor confirm accurate four-input averaging using both binary and redundant signed ternary encoding schemes, and hardware emulation shows that our scheme supports distributed gradient reduction in LLM training with accuracy close to a digital BF16 baseline while avoiding the instability of pure analog accumulation.

These results establish computation-in-transit as a realistic primitive that challenges the traditional separation of communication and computation. Our approach reduces energy consumption because it enables averaging and routing to be implemented by the same photonic device hardware. As a result, computation adds essentially no marginal electrical energy beyond programming the mesh. Our analytical model quantifies how computation-in-transit scales with the mesh size and number of endpoints. It predicts that larger photonic collectives will be limited not only by mesh resources and path loss, but also by detector power resolution as output levels become increasingly dense. More broadly, the principle demonstrated here suggests that programmable integrated photonics can serve as a low-power computing substrate in which communication and linear computation arise from the same physical process.

\section{Methods}\label{sec:methods}

\subsection{Programmable photonic hardware}

We perform all optical experiments on a commercial programmable integrated photonic processor, the iPronics SmartLight Processor V1~\cite{perez2024general}. The device implements a hexagonal mesh of 72 programmable unit cells (PUCs) on a silicon-on-insulator platform with 40 optical ports. Each PUC is a Mach--Zehnder interferometer with two 50/50 directional couplers and a thermo-optic phase shifter on each arm. The vendor control software sets the differential phase $\phi$ of every PUC independently. We program each PUC into one of the BAR ($\phi=\pi$), CROSS ($\phi=0$), or SPLIT ($\phi=\pi/2$) states through this interface and leave all unused PUCs inactive. Perimeter ports contain on-chip photodiodes from which we read the received optical power at output ports. The heater power per PUC is 0.23--2.68~mW (mean 1.25~mW), which we compute from the driven phase reported by the vendor SDK and the datasheet $P_\pi$ of 1.34~mW; the SDK's own power estimate agrees to within 3\%. The SDK offers a readout speed of ${<}11$~ms for 50 channels. We rely on the vendor's proprietary heater calibration at device initialization and did not introduce any PUC calibration procedure ourselves.

\subsection{Optical sources and testbed}
The testbed combines the photonic processor with four independent C-band (1550~nm) laser sources. One source is the processor's built-in laser while the other three are standalone distributed feedback (DFB) lasers of the same type provided by Aerodiode. The four sources do not share a common phase reference, similar to a multi-GPU system where each GPU has its own transceiver, thereby enabling the incoherent averaging of Eq.~\eqref{eq:averaging} without phase locking. We connect the three Aerodiode lasers to ports 5, 6, and 34, and the built-in laser to port 35.

\subsection{Loss characterization}
We measure the optical loss on the iPronics SmartLight Processor. First, we measure the per-PUC transfer loss and insertion loss by varying path lengths, using only BAR and CROSS states. We set the launch power of the SmartLight's built-in laser to +5 dBm, the minimum non-zero value the API allows us to set, and then measure input power with an external photodetector and output power with on-chip photodiodes. We fit a linear estimator of loss vs. path length from our hardware measurements. The slope is the mean loss per PUC, 0.56 dB (min: 0.33 dB, max: 0.72 dB), and the intercept is the total insertion loss, 10.9 dB. These measured values are used as the inputs for loss parameters in our analytical model.

Next, we measure the loss from splitting the optical signal (SPLIT PUC). We fix a 7-PUC path along the shortest route from port 35 to port 2, and initially set each PUC's state to CROSS/BAR to perform routing along the path. Then, we incrementally modify each PUC along the path from a routing state (CROSS/BAR) to a SPLIT. In each state $i \in \{0,\ldots,6\}$, with $i$ of the PUCs along the path in a SPLIT state, we record the received optical power at port 2 via its internal photodiode. This procedure ensures measurement of the loss induced by splitting while controlling for the exact PUCs and photodiode. The output power (in dBm) decreases linearly with the number of SPLIT PUCs, at 3.03~dB per SPLIT (Fig.~\ref{fig:overview}a).

\subsection{Setting input powers}
Setting the power level for each symbol value (\eg $a_{i} \in \{-1, 0, +1\}$) requires calibration of the \emph{inputs} to handle several sources of heterogeneity across input--output pairs. Each input experiences a different fiber-to-chip coupling loss, so an external measurement of laser power is an inaccurate estimate of the power launched into the mesh. Further, each output port has a different photodiode with its own fabrication and measurement offset. Schemes with multiple non-zero input power levels, such as our signed ternary scheme, introduce an additional challenge, as doubling the external power setting may not double the power launched into the mesh. However, the input optical intensity corresponding to each level must be consistent across all inputs for accurate photonic averaging. The $-1$ symbol is zero launch power for all inputs, so we use the following procedure to obtain each laser's power settings for the $0$ and $+1$ symbols, which we refer to as the laser's $0$ and $+1$ states.
\begin{enumerate}
\item Program the four-input butterfly averaging circuit (Fig.~\ref{fig:mesh}b) and set all lasers to zero optical power.
\item Select the built-in laser (connected to port 35) as a stable reference, due to its limited programmability compared to the Aerodiode lasers. Set the reference laser's launch power to ${+}5$~dBm via the SDK, its \emph{minimum} supported power setting, and establish this value as its $0$ state. With all other lasers at zero launch power, record the received power (in dBm) measured by the internal photodiode at each output port $j$ as $P_j$, and establish $\vec{v} = [P_{1}, P_{2}, P_{9}, P_{10}]$ as the baseline (as our butterfly averaging circuit in Fig.~\ref{fig:mesh}b uses output ports 1, 2, 9, and 10 on the SmartLight).
\item Turn the built-in laser off, and then repeat the following procedure for each of the three Aerodiode lasers:
\begin{enumerate}
    \item Set all other lasers (including the reference) to zero power.
    \item Set the laser under calibration to an initial power and measure the received power vector $\vec{u}$ across all four output ports.
    \item Calculate $d(\vec{u},\vec{v}) = \frac{1}{4}\sum_{j}(u_j - v_j)$, the mean difference across output ports between the measured reading and the expected reading, based on the reference laser, for a single $0$ input (with all other inputs at $-1$). Given a tolerance $\epsilon$ (in our case $\epsilon \approx 0.05$~dB), if $d(\vec{u},\vec{v})>\epsilon$, decrease the laser power, and if $d(\vec{u},\vec{v})<-\epsilon$, increase the laser power, re-measuring $\vec{u}$ until $|d(\vec{u},\vec{v})| \le \epsilon$. The \emph{mean} across ports is important because solely comparing power received at a single port can lead to incorrect tuning due to fabrication offsets of SPLIT PUCs in the mesh (for which we rely on the vendor's initial calibration). Note that this procedure does not resolve per-port offsets due to different path lengths and photodiodes; we handle this with per-port normalization of received power (\S\ref{subsec:avg}).
    \item Record the final \emph{external} power setting that achieves the tolerance as this laser's $0$ state, along with the corresponding vector $\vec{u}$.
\end{enumerate}
\item To obtain the $+1$ power level, repeat this procedure for each of the four lasers:
\begin{enumerate}
    \item Set all other lasers to zero power.
    \item Set the laser under calibration to an initial power and measure the received power vector $\vec{u}_2$ across all four output ports.
    \item Calculate $d(\vec{u}_2,\vec{u})$, the mean difference across output ports between this laser set to $+1$ and set to $0$ (with all other inputs at $-1$), where $\vec{u}$ is the vector recorded for this laser's $0$ state ($\vec{u}=\vec{v}$ for the reference). If $d(\vec{u}_2, \vec{u})> 3+\epsilon$, decrease the laser power, and if $d(\vec{u}_2,\vec{u})<3-\epsilon$, increase the laser power, re-measuring $\vec{u}_2$ until $d(\vec{u}_2,\vec{u})$ is within $3 \pm \epsilon$~dB. In this case, the difference should be $\sim 3$ dB because the +1 state should provide double the power of the 0 state and 3 dB corresponds to doubling in linear units.
    \item Record the \emph{external} power setting that achieves the tolerance as this laser's $+1$ state. For the built-in laser, this corresponds to an external setting of 8.25 dBm.
\end{enumerate}
\end{enumerate}

The above procedure is only run once before all experiments and identifies the power levels for the signed ternary experiments. For binary encoding, we use the $-1$ symbol's setting (laser off) for a $0$ bit and the $0$ symbol's setting for a $1$ bit, thereby using only half the range in optical intensity.

\subsection{Averaging experiments}
\label{subsec:avg}
For the four-input experiments, we program the butterfly circuit of Fig.~\ref{fig:mesh}b to perform recursive averaging. For different combinations of input symbols, we fix the launch powers and record 100 measurements at each output port via the on-chip photodiodes. The measurements are collected by polling the vendor SDK in a loop with no added delay, and the 100 readings are collected simultaneously across all ports in ${\approx}0.5$~s. For binary encoding we measure all $2^4=16$ combinations, while for signed ternary we measure 30 of the 81 input combinations. These combinations span all nine output levels and are specifically chosen to include ``worst-case'' combinations that a per-port linear model (fitted to the single-input strings) predicts to have the smallest decision margins. In each experiment, laser launch power is set by the API exposed by the Aerodiode lasers and the SmartLight processor, and symbol sequences are executed back to back with no recalibration. Because the loss from each input to each output differs by a constant that depends on path length, we normalize the readings at each port by that port's measured response to the all-$(+1)$ and all-$(-1)$ inputs, which linearly maps the received power onto the symbol range $[-1,+1]$ for the signed ternary experiments; for binary, we use an identical procedure but instead normalize by the power levels in the all-$(0)$ and all-$(1)$ inputs to obtain a symbol range of $[0,1]$. Figs.~\ref{fig:overview}b and~\ref{fig:overview}c plot the mean of the 100 normalized readings for each port alongside the expected arithmetic mean of the transmitted symbols. The largest standard deviation across the 100 readings of any port and input combination is $1.9\times10^{-4}$~mW for binary encoding and $4.6\times10^{-4}$~mW for signed ternary encoding. In signed ternary, the receiver classifies each normalized reading to the nearest of the $2N{+}1$ representable levels, with decision thresholds at the midpoints between adjacent levels. 

\subsection{Distributed training evaluation}

We evaluate the effect of the fixed-point encoding on data-parallel fine-tuning~\cite{wang2023self} of the Llama-3.2-1B large language model~\cite{grattafiori2024llama} on the Alpaca instruction-tuning dataset~\cite{alpaca} across four NVIDIA A100 GPUs with 40~GB of memory each. Each GPU has a full model replica and computes gradients on its local batch, and the four GPUs synchronize their gradients using bucketed \allreduce during each backward pass. We train for one epoch and report the training loss at every iteration, smoothed as a moving average over 50 iterations (Figs.~\ref{fig:overview}d,e). The training runs do not pass optical signals through the mesh. Instead, we emulate the photonic \allreduce in software by replaying measurements from our hardware experiments. For the BF16 baseline, we use the standard digital \allreduce. For the signed ternary scheme ($L=16$, $k=10$), we decompose each averaged gradient into 16 symbols, each taking one of the $2N{+}1=9$ levels of a four-input average. We then replace the symbol with a reading drawn randomly from our normalized hardware measurements at that level, and reassemble the noised gradient. With thresholded detection (our scheme), we classify these values into the $2N+1$ discrete levels before returning them to the training loop, while the ``pure analog'' baseline forgoes thresholding and directly applies this value. For the integer baseline, each GPU quantizes its local gradient to a 16-bit integer over the same range $\pm127$.

We use the \texttt{AdamW} optimizer with \texttt{weight\_decay=0}, a learning rate of $2\times10^{-5}$ with a cosine scheduler, and train for one epoch (1{,}462 steps). The sequence length is 1024, the local batch size is 8 per GPU (\ie 32 in total across 4 GPUs), and we hold 10\% of the dataset out for the validation split (split seed 42) and evaluate on it every 200 steps. We run each training experiment across three random seeds (1337, 2024, 7) to ensure results are robust to sampling noise.

\subsection{Communication-time model}

We use the $\alpha$--$\beta$--$\gamma$ model of collective communication~\cite{hockney1994communication} to compare our scheme's communication time to that of the ring and recursive halving-doubling \allreduce algorithms. In this model, $\alpha$ is the fixed cost of a transfer, $\beta$ is the inverse bandwidth, and $\gamma$ is the per-byte cost of local computation. Recursive halving-doubling on a circuit-switched photonic interconnect additionally incurs a reconfiguration delay $r$ in every round. On the SmartLight Processor, we measure $r\approx50$~ms by timing a change of PUC states through the vendor interface.

\subsection{Analytical model}
We model our scheme on a hexagonal programmable photonic mesh of radius $R$, where each edge is a PUC itself and $N=2^m$ endpoints inject one optical signal and receive one optical output. In SPLIT mode, the PUC averages two incoherent optical intensities and emits the same average on both outputs, so the one-shot \allreduce can be represented as a butterfly network with $m=\log_2 N$ stages.

\subsubsection{Mesh topology}
A hexagonal mesh of radius $R$ has cells indexed by axial coordinates $(q,r)$ with $\max(|q|,|r|,|q+r|) \le R$ (Fig.~\ref{fig:n_scaling_vs_R}a). The total number of hexagons in a radius-$R$ mesh is $H(R) = 1 + \sum_{k=1}^{R} 6k = 3R^2 + 3R + 1$.
Next, we quantify the number of PUCs in the mesh. For each hexagon in the mesh, we distinguish between \emph{internal edges}, which are shared between two hexagons within the mesh, and \emph{boundary} edges, which lie along the perimeter and thus only belong to one hexagon. Among the hexagons in the outermost ring, $6$ are at the corners (3 boundary edges each) while the remaining $6(R-1)$ have 2 boundary edges each (for $R \ge 1$):
\begin{align}
\Ebnd(R) &= (6 \cdot 3) + (2 \cdot 6(R-1)) = 12R + 6 \\
\Eint(R) &= \frac{1}{2}(6 H(R) - \Ebnd(R)) = 9R^2 + 3R
\end{align}
Each boundary PUC exposes two outward-facing waveguide ends, yielding a maximum possible I/O port count of $\Kmax(R) = 2\,\Ebnd(R) = 24R + 12$. Since each compute unit requires one input port and one output port, the port constraint is $N \le \frac{1}{2}\Kmax(R) = 12R + 6$.

\subsubsection{Internal-resource constraint}
\label{sec:path-lengths}
We quantify the number of \emph{distinct internal PUCs}, $\Tint(N,R)$, required to construct the butterfly averaging circuit among $N$ endpoints in a radius-$R$ hexagonal mesh. Let $\havg(N,R)$ denote the average number of internal PUC traversals along an input-to-output signal path. We count every traversal as a distinct PUC to provide an upper bound on the number of distinct PUCs required (as paths sharing a SPLIT PUC would only reduce this bound):
\begin{equation}
\Tint(N,R)\lesssim N\havg(N,R).
\label{eq:tintgeneric}
\end{equation}
The circuit is constrained by the number of internal PUCs available in the mesh
\begin{equation}
N\havg(N,R) \;\lesssim\; \Eint(R)=9R^2+3R.
\label{eq:internalgeneric_method}
\end{equation}
Because $\havg(N,R)$ is dependent on $R$, we write
\begin{equation}
\havg(N,R)\approx cR,
\label{eq:cr_method}
\end{equation}
where $c$ is a layout-dependent constant set by the compiled routes. While shortest paths between I/O ports are on average approximately $2.6R$--$3R$, the diameter of the mesh is $4R+3$. We use the diameter value of $c=4$ for Fig.~\ref{fig:n_scaling_vs_R}b as a conservative choice, since any input port can reach any output port by traversing the diameter (Fig.~\ref{fig:n_scaling_vs_R}a). Substituting Eq.~\eqref{eq:cr_method} into Eq.~\eqref{eq:internalgeneric_method} and solving for the positive root of the resulting quadratic shows that the mesh radius must grow linearly:
\begin{equation}
R\gtrsim \frac{cN - 3}{9}.
\label{eq:asympc_method}
\end{equation}

\subsubsection{Multilevel detection constraint}
Consider an encoding scheme in which senders can transmit from a set of $M$ uniformly spaced values. In our signed ternary scheme, $M=3$ because device $d$ can only transmit symbols $a^{(d)}{\in}\{-1,0,+1\}$ whereas $M=2$ (\ie $a^{(d)}{\in}\{0,1\}$) for binary integer quantization~\cite{wu2025optical}. 

Each input-to-output path experiences a total loss from the fixed insertion loss $\Lins$ and loss from every traversed PUC $\lpuc$, all in dB:
\begin{equation}
    \Lpath=\Lins+\havg(N,R)\,\lpuc,
    \label{eq:lpath_method}
\end{equation}
where $\havg(N,R)$ is the average input-to-output path length (\S\ref{sec:path-lengths}). Eq.~\eqref{eq:lpath_method} only accounts for PUC routing losses; the $\log_2{N}$ SPLIT PUCs per path increase loss through power division, which we account for through Eq.~\eqref{eq:attenuation}.

On each output port, the received power (in linear units) for the averaged symbol $\bar{a} = \frac{1}{N}\sum_{d=1}^{N}a^{(d)}$ is
$P_{\mathrm{rx}}(\bar{a})=10^{-L_{\mathrm{path}}/10}\,P_{\mathrm{tx}}(\bar{a})$, where $P_{\mathrm{tx}}(\cdot)$ maps a symbol linearly to launch power (\eg Eq.~\eqref{eq:ptx} for signed ternary). Since $\bar{a}$ takes values on a uniform grid of $(M-1)N+1$ points due to the equal spacing of the $M$ possible input values, the spacing between adjacent \emph{received} levels is
\begin{equation}
\Delta P_{\mathrm{level}}=\frac{\Pzero}{(M-1)\,N}\,10^{-L_{\mathrm{path}}/10},
\label{eq:attenuation}
\end{equation}
where the highest input symbol (\eg $+1$ in signed ternary) launches $\Pzero$ optical power and the lowest input symbol (\eg $-1$ in signed ternary) launches zero power. Our signed ternary scheme ($M=3$) yields $\Delta P_{\mathrm{level}}=\Pzero/(2N)$ while a binary scheme ($M=2$) yields $\Pzero/N$ (before path loss).

To ensure received signals exceed the absolute noise floor, we define $\Deltasens$ as the receiver's minimum resolvable power difference across all pairs of adjacent levels. Thus, accurately recovering an averaged symbol requires
\begin{equation}
\Delta P_{\mathrm{level}}\ge \Deltasens.
\label{eq:deltaeff_req_method}
\end{equation}
Substituting Eqs.~\eqref{eq:lpath_method} and~\eqref{eq:attenuation} into Eq.~\eqref{eq:deltaeff_req_method} yields
\begin{equation}
\frac{\Pzero}{(M-1)\,N}\,10^{-(\Lins+\havg(N,R)\,\lpuc)/10} \ge \Deltasens.
\end{equation}
Solving Eq.~\eqref{eq:internalgeneric_method} with equality results in a minimum feasible radius of $R = (cN-3)/9$. Thus, we substitute $\havg(N,R) = cR = \frac{c(cN-3)}{9}$ and rearrange to obtain
\begin{equation}
N\cdot 10^{(\frac{c^2}{9} \cdot \lpuc \cdot N)/10} \le \frac{\Pzero \cdot 10^{-(\Lins - c\lpuc/3)/10}}{(M-1)\Deltasens}.
\label{eq:detect_exact_method}
\end{equation}
Taking $10\log_{10}$ of both sides gives
\begin{equation}
10\log_{10} N + \frac{c^2}{9} \lpuc N \le 10\log_{10}\!\left(\frac{\Pzero}{(M-1)\,\Deltasens}\right) - \Lins + \frac{c\,\lpuc}{3}.
\end{equation}
Since $10\log_{10} N \ge 0$ for $N \ge 1$, dropping this non-negative term yields the following upper bound:
\begin{equation}
N \le \frac{9}{c^2\,\lpuc}\left[10\log_{10}\!\left(\frac{\Pzero}{(M-1)\,\Deltasens}\right) - \Lins + \frac{c\,\lpuc}{3}\right].
\label{eq:detect_mod_method}
\end{equation}
We can also obtain a tighter bound by solving Eq.~\eqref{eq:detect_exact_method} exactly without dropping the $10\log_{10}N$ term:
\begin{equation}
N \le \frac{W_0(\kappa A)}{\kappa}, \qquad \kappa = \frac{c^2\,\lpuc\ln 10}{90}, \qquad A = \frac{\Pzero\,10^{-(\Lins - c\lpuc/3)/10}}{(M-1)\,\Deltasens},
\label{eq:detect_lambert_method}
\end{equation}
where $W_0$ is the principal branch of the Lambert $W$ function~\cite{corless1996lambertw}.

For Fig.~\ref{fig:n_scaling_vs_R}b, we use $\Pzero = 10$~dBm, $\lpuc = 0.56$~dB, $c = 4$, $M = 3$, and $\Lins \in \{3, 5, 10\}$~dB. We set $\Deltasens = 2Q\sigma_P$ for a thermal-noise-limited receiver~\cite{agrawal2002fiber} with $\sigma_P = i_n\sqrt{B}/\mathcal{R}$, where we use representative values $i_n = 15$~pA/$\sqrt{\mathrm{Hz}}$, $\mathcal{R} = 0.9$~A/W, $Q = 3.5$ (KP4 FEC threshold), and $B$ is half the symbol rate. This yields $\Deltasens \approx 8$, $13$, and $18$~$\mu$W at 10, 25, and 50~GBd, respectively.
\backmatter

\bmhead{Acknowledgements}
We thank Daniel P\'erez-L\'opez for helpful discussions. This work was supported in part by the National Science Foundation under Awards 2444537 and 2435852. It was also supported in part by ACE, one of the seven centers in JUMP 2.0, a Semiconductor Research Corporation (SRC) program sponsored by DARPA. A.D. is supported by the NSF Graduate Research Fellowship.

\bmhead{AI Usage}
The authors used AI tools to assist with proofreading, creating figures, coding, and checking and refining the analytical model. The authors reviewed all AI-assisted output and take full responsibility for the paper's contents.

\setlength{\bibsep}{0.85em}
\bibliography{sample}

\begin{thebibliography}{10}
\expandafter\ifx\csname url\endcsname\relax
  \def\url#1{\burl{#1}}\fi
\expandafter\ifx\csname urlprefix\endcsname\relax\def\urlprefix{URL }\fi
\providecommand{\bibinfo}[2]{#2}
\providecommand{\eprint}[2][]{\url{#2}}
\providecommand{\doi}[1]{\url{https://doi.org/#1}}
\bibcommenthead

\bibitem{park2023serdes}
\bibinfo{author}{Park, H.} \emph{et~al.}
\newblock \bibinfo{title}{{A 4.63 pJ/b 112Gb/s DSP-Based PAM-4 Transceiver for a Large-Scale Switch in 5nm FinFET}}.
\newblock \emph{\bibinfo{journal}{2023 IEEE International Solid-State Circuits Conference (ISSCC)}} \bibinfo{pages}{5--7} (\bibinfo{year}{2023}).

\bibitem{cheng2018photonic}
\bibinfo{author}{Cheng, Q.}, \bibinfo{author}{Rumley, S.}, \bibinfo{author}{Bahadori, M.} \& \bibinfo{author}{Bergman, K.}
\newblock \bibinfo{title}{Photonic switching in high performance datacenters [invited]}.
\newblock \emph{\bibinfo{journal}{Optics Express}} \textbf{\bibinfo{volume}{26}}, \bibinfo{pages}{16022--16043} (\bibinfo{year}{2018}).

\bibitem{minkenberg2021copkgd}
\bibinfo{author}{Minkenberg, C.}, \bibinfo{author}{Krishnaswamy, R.}, \bibinfo{author}{Zilkie, A.} \& \bibinfo{author}{Nelson, D.}
\newblock \bibinfo{title}{Co-packaged datacenter optics: Opportunities and challenges}.
\newblock \emph{\bibinfo{journal}{IET Optoelectronics}} \textbf{\bibinfo{volume}{15}}, \bibinfo{pages}{77--91} (\bibinfo{year}{2021}).

\bibitem{miller2017attojoule}
\bibinfo{author}{Miller, D.~A.}
\newblock \bibinfo{title}{Attojoule optoelectronics for low-energy information processing and communications}.
\newblock \emph{\bibinfo{journal}{Journal of Lightwave Technology}} \textbf{\bibinfo{volume}{35}}, \bibinfo{pages}{346--396} (\bibinfo{year}{2017}).

\bibitem{graham2016sharpin}
\bibinfo{author}{Graham, R.~L.} \emph{et~al.}
\newblock \bibinfo{title}{{Scalable Hierarchical Aggregation Protocol (SHArP): A Hardware Architecture for Efficient Data Reduction}}.
\newblock \emph{\bibinfo{journal}{2016 First International Workshop on Communication Optimizations in HPC (COMHPC)}} \bibinfo{pages}{1--10} (\bibinfo{year}{2016}).

\bibitem{perez2024general}
\bibinfo{author}{P{\'e}rez-L{\'o}pez, D.} \emph{et~al.}
\newblock \bibinfo{title}{General-purpose programmable photonic processor for advanced radiofrequency applications}.
\newblock \emph{\bibinfo{journal}{Nature Communications}} \textbf{\bibinfo{volume}{15}}, \bibinfo{pages}{1563} (\bibinfo{year}{2024}).

\bibitem{perez2024scalin}
\bibinfo{author}{P{\'e}rez, D.} \& \bibinfo{author}{Capmany, J.}
\newblock \bibinfo{title}{Scalable analysis for arbitrary photonic integrated waveguide meshes}.
\newblock \emph{\bibinfo{journal}{Optica}} \textbf{\bibinfo{volume}{6}}, \bibinfo{pages}{19--27} (\bibinfo{year}{2019}).

\bibitem{pipswitch}
\bibinfo{author}{Ding, E.} \& \bibinfo{author}{Singh, R.}
\newblock \bibinfo{title}{{PipSwitch}: A circuit switch using programmable integrated photonics}.
\newblock \emph{\bibinfo{journal}{Optical Fiber Communication Conference (OFC)}} \bibinfo{pages}{W2A.41} (\bibinfo{year}{2025}).

\bibitem{wright2021deep}
\bibinfo{author}{Wright, L.~G.} \emph{et~al.}
\newblock \bibinfo{title}{Deep physical neural networks trained with backpropagation}.
\newblock \emph{\bibinfo{journal}{Nature}} \textbf{\bibinfo{volume}{601}}, \bibinfo{pages}{549--555} (\bibinfo{year}{2022}).

\bibitem{shen2017deep}
\bibinfo{author}{Shen, Y.} \emph{et~al.}
\newblock \bibinfo{title}{Deep learning with coherent nanophotonic circuits}.
\newblock \emph{\bibinfo{journal}{Nature Photonics}} \textbf{\bibinfo{volume}{11}}, \bibinfo{pages}{441--446} (\bibinfo{year}{2017}).

\bibitem{tait2017parallel}
\bibinfo{author}{Tait, A.~N.} \emph{et~al.}
\newblock \bibinfo{title}{Neuromorphic photonic networks using silicon photonic weight banks}.
\newblock \emph{\bibinfo{journal}{Scientific Reports}} \textbf{\bibinfo{volume}{7}}, \bibinfo{pages}{7430} (\bibinfo{year}{2017}).

\bibitem{feldmann2021parallel}
\bibinfo{author}{Feldmann, J.} \emph{et~al.}
\newblock \bibinfo{title}{Parallel convolutional processing using an integrated photonic tensor core}.
\newblock \emph{\bibinfo{journal}{Nature}} \textbf{\bibinfo{volume}{589}}, \bibinfo{pages}{52--58} (\bibinfo{year}{2021}).

\bibitem{harris2018linear}
\bibinfo{author}{Harris, N.~C.} \emph{et~al.}
\newblock \bibinfo{title}{Linear programmable nanophotonic processors}.
\newblock \emph{\bibinfo{journal}{Optica}} \textbf{\bibinfo{volume}{5}}, \bibinfo{pages}{1623--1631} (\bibinfo{year}{2018}).

\bibitem{bogaerts2020programmable}
\bibinfo{author}{Bogaerts, W.} \emph{et~al.}
\newblock \bibinfo{title}{Programmable photonic circuits}.
\newblock \emph{\bibinfo{journal}{Nature}} \textbf{\bibinfo{volume}{586}}, \bibinfo{pages}{207--216} (\bibinfo{year}{2020}).

\bibitem{devraj2026lightreduce}
\bibinfo{author}{Devraj, A.}, \bibinfo{author}{Owens, B.}, \bibinfo{author}{P{\'e}rez-L{\'o}pez, D.} \& \bibinfo{author}{Singh, R.}
\newblock \bibinfo{title}{{In-Network Analog ALLREDUCE for ML with Programmable Integrated Photonics}}.
\newblock \emph{\bibinfo{journal}{Optical Fiber Communication Conference}} \bibinfo{pages}{Th3H--3} (\bibinfo{year}{2026}).

\bibitem{mandelwolf1965}
\bibinfo{author}{Mandel, L.} \& \bibinfo{author}{Wolf, E.}
\newblock \bibinfo{title}{Coherence properties of optical fields}.
\newblock \emph{\bibinfo{journal}{Reviews of Modern Physics}} \textbf{\bibinfo{volume}{37}}, \bibinfo{pages}{231} (\bibinfo{year}{1965}).

\bibitem{forrester1955}
\bibinfo{author}{Forrester, A.~T.}, \bibinfo{author}{Gudmundsen, R.~A.} \& \bibinfo{author}{Johnson, P.~O.}
\newblock \bibinfo{title}{Photoelectric mixing of incoherent light}.
\newblock \emph{\bibinfo{journal}{Physical Review}} \textbf{\bibinfo{volume}{99}}, \bibinfo{pages}{1691} (\bibinfo{year}{1955}).

\bibitem{harris2014efficient}
\bibinfo{author}{Harris, N.~C.} \emph{et~al.}
\newblock \bibinfo{title}{Efficient, compact and low loss thermo-optic phase shifter in silicon}.
\newblock \emph{\bibinfo{journal}{Optics Express}} \textbf{\bibinfo{volume}{22}}, \bibinfo{pages}{10487--10493} (\bibinfo{year}{2014}).

\bibitem{lu2017performance}
\bibinfo{author}{Lu, Z.} \emph{et~al.}
\newblock \bibinfo{title}{Performance prediction for silicon photonics integrated circuits with layout-dependent correlated manufacturing variability}.
\newblock \emph{\bibinfo{journal}{Optics Express}} \textbf{\bibinfo{volume}{25}}, \bibinfo{pages}{9712--9733} (\bibinfo{year}{2017}).

\bibitem{data-parallelism}
\bibinfo{author}{Li, S.} \emph{et~al.}
\newblock \bibinfo{title}{{PyTorch Distributed: Experiences on Accelerating Data Parallel Training}}.
\newblock \emph{\bibinfo{journal}{Proc. VLDB Endow.}} \textbf{\bibinfo{volume}{13}}, \bibinfo{pages}{3005--3018} (\bibinfo{year}{2020}).

\bibitem{wang2023self}
\bibinfo{author}{Wang, Y.} \emph{et~al.}
\newblock \bibinfo{title}{{Self-instruct: Aligning language models with self-generated instructions}}.
\newblock \emph{\bibinfo{journal}{Proceedings of the 61st annual meeting of the association for computational linguistics (volume 1: long papers)}} \bibinfo{pages}{13484--13508} (\bibinfo{year}{2023}).

\bibitem{grattafiori2024llama}
\bibinfo{author}{Grattafiori, A.} \emph{et~al.}
\newblock \bibinfo{title}{{The Llama 3 Herd of Models}}.
\newblock \emph{\bibinfo{journal}{arXiv preprint arXiv:2407.21783}}  (\bibinfo{year}{2024}).

\bibitem{alpaca}
\bibinfo{author}{Taori, R.} \emph{et~al.}
\newblock \bibinfo{title}{{Stanford Alpaca: An Instruction-following LLaMA Model}}.
\newblock \bibinfo{howpublished}{\url{https://github.com/tatsu-lab/stanford_alpaca}} (\bibinfo{year}{2023}).

\bibitem{wu2025optical}
\bibinfo{author}{Wu, Y.} \emph{et~al.}
\newblock \bibinfo{title}{{Optical AllReduce: Ready to Eliminate Intra-DC In-cast Vulnerability for Deep Learning Training}}.
\newblock \emph{\bibinfo{journal}{Optical Fiber Communication Conference (OFC)}} \bibinfo{pages}{W4D.5} (\bibinfo{year}{2025}).

\bibitem{thakur2005optimization}
\bibinfo{author}{Thakur, R.}, \bibinfo{author}{Rabenseifner, R.} \& \bibinfo{author}{Gropp, W.}
\newblock \bibinfo{title}{{Optimization of collective communication operations in MPICH}}.
\newblock \emph{\bibinfo{journal}{The International Journal of High Performance Computing Applications}} \textbf{\bibinfo{volume}{19}}, \bibinfo{pages}{49--66} (\bibinfo{year}{2005}).

\bibitem{lacroix2021serdes}
\bibinfo{author}{LaCroix, M.-A.} \emph{et~al.}
\newblock \bibinfo{title}{{A 116Gb/s DSP-Based Wireline Transceiver in 7nm CMOS Achieving 6pJ/b at 45dB Loss in PAM-4/Duo-PAM-4 and 52dB in PAM-2}}.
\newblock \emph{\bibinfo{journal}{IEEE International Solid-State Circuits Conference (ISSCC)}} \textbf{\bibinfo{volume}{64}}, \bibinfo{pages}{132--134} (\bibinfo{year}{2021}).

\bibitem{horowitz2014energy}
\bibinfo{author}{Horowitz, M.}
\newblock \bibinfo{title}{{Computing's Energy Problem (and what we can do about it)}}.
\newblock \emph{\bibinfo{journal}{IEEE International Solid-State Circuits Conference Digest of Technical Papers (ISSCC)}} \bibinfo{pages}{10--14} (\bibinfo{year}{2014}).

\bibitem{perez2017multipurpose}
\bibinfo{author}{P{\'e}rez, D.} \emph{et~al.}
\newblock \bibinfo{title}{Multipurpose silicon photonics signal processor core}.
\newblock \emph{\bibinfo{journal}{Nature Communications}} \textbf{\bibinfo{volume}{8}}, \bibinfo{pages}{636} (\bibinfo{year}{2017}).

\bibitem{hockney1994communication}
\bibinfo{author}{Hockney, R.~W.}
\newblock \bibinfo{title}{{The communication challenge for MPP: Intel Paragon and Meiko CS-2}}.
\newblock \emph{\bibinfo{journal}{Parallel Computing}} \textbf{\bibinfo{volume}{20}}, \bibinfo{pages}{389--398} (\bibinfo{year}{1994}).

\bibitem{corless1996lambertw}
\bibinfo{author}{Corless, R.~M.}, \bibinfo{author}{Gonnet, G.~H.}, \bibinfo{author}{Hare, D.~E.}, \bibinfo{author}{Jeffrey, D.~J.} \& \bibinfo{author}{Knuth, D.~E.}
\newblock \bibinfo{title}{On the {Lambert W} function}.
\newblock \emph{\bibinfo{journal}{Advances in Computational Mathematics}} \textbf{\bibinfo{volume}{5}}, \bibinfo{pages}{329--359} (\bibinfo{year}{1996}).

\bibitem{agrawal2002fiber}
\bibinfo{author}{Agrawal, G.~P.}
\newblock \emph{\bibinfo{title}{Fiber-optic communication systems}} \bibinfo{edition}{3} edn (\bibinfo{publisher}{Wiley-Interscience, New York}, \bibinfo{year}{2002}).

\end{thebibliography}

\end{document}